\documentclass[11pt]{article}
\usepackage{iftex}\ifPDFTeX\usepackage[T1]{fontenc}\fi
\usepackage[letterpaper,margin=1in]{geometry}
\usepackage{libertinus}
\ifPDFTeX\usepackage{libertinust1math}\fi
\usepackage{microtype}
\usepackage[table]{xcolor}
\usepackage{booktabs,longtable,array,tabularx,multirow}
\usepackage{graphicx}
\usepackage{titlesec,fancyhdr,enumitem}
\usepackage[round,authoryear]{natbib}
\usepackage{caption}
\usepackage{placeins,float}
\usepackage{xurl}
\usepackage[colorlinks,allcolors=linkblue]{hyperref}
\definecolor{cF}{HTML}{2374D6}\definecolor{cI}{HTML}{EA6A1F}\definecolor{cC}{HTML}{00A58C}
\definecolor{cD}{HTML}{8E2A6B}\definecolor{cS}{HTML}{7D8590}
\definecolor{linkblue}{HTML}{1B4F91}
\newcommand{\nw}[1]{\ifcase\numexpr#1\relax zero\or one\or two\or three\or four\or five\or six\or seven\or eight\or nine\else#1\fi}
\newcommand{\chip}[1]{{\setlength{\fboxsep}{1.7pt}\colorbox{c#1}{\sffamily\bfseries\fontsize{6.6}{7}\selectfont\color{white}#1}}\hspace{1.5pt}}
\newcommand{\blockrow}[2]{\multicolumn{#1}{@{}l}{\itshape #2}\\[1pt]}
\newcolumntype{L}[1]{>{\raggedright\arraybackslash}p{#1}}
\newcolumntype{Y}{>{\raggedright\arraybackslash}X}
\titleformat{\section}{\Large\bfseries}{\thesection}{.7em}{}
\titleformat{\subsection}{\large\bfseries}{\thesubsection}{.6em}{}
\titleformat{\paragraph}[runin]{\normalsize\bfseries}{}{0pt}{}[.]
\titlespacing*{\section}{0pt}{3.2ex plus .8ex}{1.4ex}
\titlespacing*{\subsection}{0pt}{2.6ex plus .6ex}{.9ex}
\titlespacing*{\paragraph}{0pt}{1.5ex plus .4ex}{.6em}
\newcommand{\NInc}{92}
\newcommand{\NExcl}{7}

\newcommand{\NAgg}{6}
\newcommand{\FamF}{29}

\newcommand{\FamI}{42}

\newcommand{\FamC}{25}

\newcommand{\FamD}{12}

\newcommand{\FamS}{10}

\newcommand{\NMultiMech}{25}

\newcommand{\VerPartly}{13}

\newcommand{\NOutsideWest}{40}

\newcommand{\BeliefYes}{81}
\newcommand{\BeliefNo}{7}
\newcommand{\BeliefUnclear}{4}
\newcommand{\HarmedDepictedPerson}{29}
\newcommand{\HarmedDeceivedAudience}{64}
\newcommand{\HarmedOrganisation}{18}
\newcommand{\HarmedInstitution}{11}

\newcommand{\HarmBasisSourceStated}{35}
\newcommand{\HarmBasisInferred}{53}

\newcommand{\HarmNoneRealized}{4}

\newcommand{\NPublicDenial}{37}

\newcommand{\NHumanActor}{74}
\newcommand{\CrossYes}{7}

\newcommand{\CrossUnknown}{45}

\newcommand{\NSrcURL}{206}
\newcommand{\NSrcNonEnglish}{16}

\newcommand{\NSecond}{24}
\newcommand{\NFirst}{68}

\newcommand{\NLanguages}{6}

\newcommand{\ActUnknown}{27}
\newcommand{\ActAiSystem}{18}

\newcommand{\DomPoliticsElections}{29}

\newcommand{\DomLegal}{12}

\newcommand{\RefFScene}{8}

\newcommand{\RefDParty}{9}
\newcommand{\RefDAutomated}{2}
\newcommand{\RefDPublic}{2}

\newcommand{\CtrlDetector}{6}

\newcommand{\CtrlHumanVerif}{30}
\newcommand{\CtrlPlatform}{17}
\newcommand{\CtrlLegalAny}{11}
\newcommand{\CtrlOfficialAny}{2}
\newcommand{\CtrlNoneOrUnknown}{28}

\newcommand{\NImpFin}{12}

\newcommand{\NImpFinBank}{3}
\newcommand{\NImpFinTarget}{3}
\newcommand{\NTargetStop}{4}
\newcommand{\NImpFinNone}{5}

\newcommand{\NDAutomated}{2}

\newcommand{\IinPol}{19}

\newcommand{\PolActUnknown}{15}

\newcommand{\CinLegal}{10}

\newcommand{\CinMedia}{4}

\newcommand{\HarmDemocratic}{36}

\newcommand{\HarmEpistemic}{49}

\newcommand{\SensPrimaryN}{92}

\newcommand{\SensPrimaryD}{12}

\newcommand{\SensPrimaryPol}{29}

\newcommand{\SensCheckedF}{24}

\newcommand{\SensNoBeliefNoF}{24}

\newcommand{\SensNoFraudNciiF}{24}
\newcommand{\SensNoFraudNciiI}{30}
\newcommand{\SensNoFraudNciiC}{25}

\newcommand{\SensNoAwarePolI}{16}

\newcommand{\SensFirstN}{68}
\newcommand{\SensFirstF}{22}

\newcommand{\SensFirstD}{7}

\newcommand{\SensFirstPol}{15}

\hypersetup{pdftitle={Beyond Deepfakes: Mechanisms, Harms and Controls in Documented Generative-AI Misinformation},
  pdfauthor={Jean Marie Tshimula, Ren\'e Manass\'e Galekwa, Xavier Ndona, Jean Tshibangu Muabila, Freddy Tshibumbula Kamba, John Makenga Kadiata, Kyandoghere Kyamakya, Belkacem Chikhaoui},
  pdfkeywords={generative AI, misinformation, deepfakes, impersonation, hallucination, liar's dividend, AI incidents, AI governance}}

\begin{document}
\title{\bfseries Beyond Deepfakes: Mechanisms, Harms and Controls in Documented Generative-AI Misinformation}
\author{Jean Marie Tshimula\textsuperscript{1,2}, Ren\'e Manass\'e Galekwa\textsuperscript{2,3}, Xavier Ndona\textsuperscript{4},\\
  Jean Tshibangu Muabila\textsuperscript{2,5}, Freddy Tshibumbula Kamba\textsuperscript{6}, John Makenga Kadiata\textsuperscript{7},\\
  Kyandoghere Kyamakya\textsuperscript{3,8} and Belkacem Chikhaoui\textsuperscript{1,*}\\[6pt]
  \parbox{\dimexpr\textwidth-2\tabcolsep}{\centering\footnotesize
  \textsuperscript{1}Applied Artificial Intelligence Institute, Universit\'e T\'ELUQ, Montreal, Canada;
  \textsuperscript{2}Department of Mathematics, Statistics and Computer Science, University of Kinshasa, Kinshasa, DR Congo;
  \textsuperscript{3}Institute of Smart Systems Technologies, University of Klagenfurt, Klagenfurt am W\"orthersee, Austria;
  \textsuperscript{4}Harrisburg University of Science and Technology, Harrisburg, PA, USA;
  \textsuperscript{5}Universit\'e Paris-Saclay, and De Vinci Higher Education (ESILV), Paris, France;
  \textsuperscript{6}School of Criminology, Faculty of Law, University of Kinshasa, Kinshasa, DR Congo;
  \textsuperscript{7}Department of Internal Public Law, Faculty of Law, University of Kinshasa, Kinshasa, DR Congo;
  \textsuperscript{8}Department of Electrical and Computer Engineering, Polytechnic Faculty, University of Kinshasa, Kinshasa, DR Congo.\\
  \textsuperscript{*}Corresponding author: \href{mailto:belkacem.chikhaoui@teluq.ca}{belkacem.chikhaoui@teluq.ca}}}
\date{}
\maketitle
\thispagestyle{plain}

\begin{abstract}
\noindent
Research and policy on generative-AI misinformation have concentrated on synthetic media and their detection, yet the documented record points to a more varied problem. We assembled \NInc{} incidents dated 2022 to 2026 in which generative AI produced or materially altered false content or was invoked to discredit authentic content, and coded each for its mechanism, measured outcome, harm and deciding control. We distinguish four mechanisms by what is false: the depicted scene (fabrication, \FamF{} incidents), the speaker (impersonation, \FamI{}), a system's own statement (confabulation, \FamC{}) or the claim that authentic content is synthetic (denial, \FamD{}). An incident may involve more than one. The mechanisms were associated with different harms and different responses. Realized financial losses, counted as money that victims transferred, were confined to impersonation, where the only recoveries recorded were funds frozen by banks or police. Professional sanctions occurred only in confabulation and fell on lawyers who had filed invented content. Detection tools, including watermark checks, were recorded as a deciding control in \nw{\CtrlDetector} incidents, in each case after public exposure. In \nw{\NDAutomated} incidents, a detector or chatbot itself labeled authentic content as synthetic. Because we sampled purposively and attacks that fail rarely come to light, the counts describe the documented record and measure neither prevalence nor the effectiveness of controls. In targeted impersonation, the recorded controls were the target's own recognition or question and the freezing of funds. From this pattern and from established security practice, we derive a hypothesis for testing: verification and payment procedures influence the outcome of targeted impersonation more than detection does. We match defenses to each mechanism, assess their coverage in current law and propose a research agenda.

\end{abstract}


\section{Introduction}\label{sec:intro}

On May 22, 2023, an image of an explosion near the Pentagon, probably AI-generated, spread from a verified account posing as a news service. The S\&P~500 fell by about 0.26\% within three minutes and had recovered two minutes later, before officials confirmed that no explosion had occurred \citep{foxbusiness2023pentagon,bloomberglaw2023pentagon}. The episode matches the familiar account of AI misinformation, in which a fabricated scene spreads rapidly, has a brief effect and then meets a correction.

Three other episodes do not fit this account. In early 2024, an employee of the engineering firm Arup in Hong Kong made 15 transfers totaling HK\$200~million after a video call in which the chief financial officer and other colleagues were deepfakes \citep{fortune2024arup}. In England, the High Court found that 18 of the 45 authorities cited in one case did not exist, after a client had used public AI tools and his solicitor had relied on the result \citep{ayinde2025}. In March 2026, a chatbot described as a deepfake an authentic video released to show that a head of government was alive \citep{euronews2026netanyahu}. The first case involved no public audience, the second no intention to deceive, and the third no false content other than the accusation of fakery itself.

These failures differ in their victims, their causes and the interventions that could prevent them. Much technical work nevertheless concentrates on a single question, namely whether an item was generated by a machine. The answer helps in the case of the Pentagon image. It does not help a court presented with invented case law, where the authorities themselves do not exist. When someone dismisses a genuine recording as fake, an erroneous automated answer can itself become the misinformation.

\begin{figure}[t]
\includegraphics{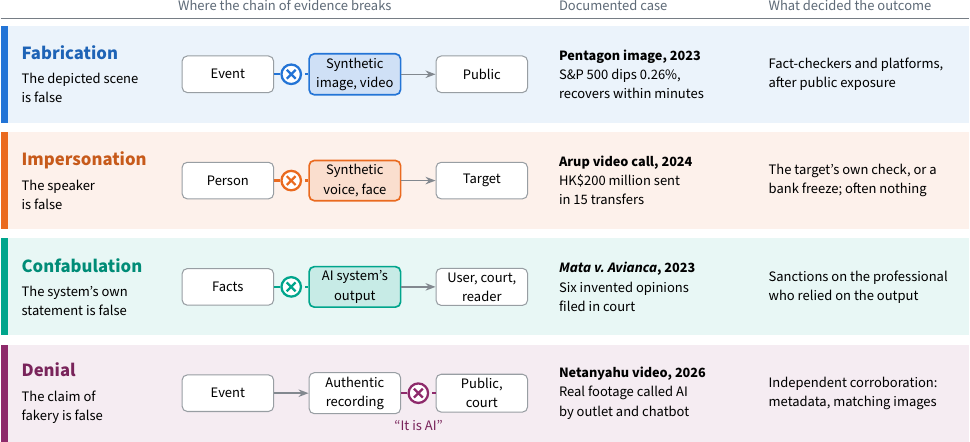}
\caption{Four mechanisms, four broken links. Each lane shows where a mechanism breaks the chain from reality to audience, one documented case, and the controls that decided outcomes in the corpus. The first three lanes show false content. The fourth shows authentic content and a false claim of fakery.}\label{fig:overview}
\end{figure}

We therefore organize the analysis around the \emph{mechanism}, which we define by what is false and which corresponds to the link in the chain of evidence that fails (Figure~\ref{fig:overview}). Fabrication breaks the link between an event and its record, impersonation that between a person and their voice or likeness, and confabulation that between the facts and what a system states. Denial leaves an authentic record intact and breaks the link between that record and the audience's trust in it. We address three research questions:

\begin{description}[style=sameline,leftmargin=3.2em,labelwidth=2.6em,itemsep=0pt,topsep=3pt,font=\bfseries]
\item[RQ1] By what mechanisms has generative AI given rise to misinformation in documented incidents?
\item[RQ2] Where, and to whom, is measurable harm documented?
\item[RQ3] Which controls decided the outcome for each mechanism, and where are the gaps?
\end{description}

To answer these questions, we compiled a corpus of \NInc{} documented incidents and coded each for its mechanism, its measured outcome and the control that decided it. The article makes four contributions.

\begin{enumerate}[itemsep=2pt,topsep=4pt]
\item \textbf{A mechanism taxonomy grounded in cases.} The taxonomy accommodates deliberate deception and unintended failure within one scheme. It also separates cases that broader categories tend to merge: false scenes of real events, consented synthetic speech, system output adopted by a professional, and denial issued by a machine.
\item \textbf{An open corpus that links mechanism, outcome and control.} Existing datasets code harms, causes or consequences. To our knowledge, none records for each incident both a sourced outcome and the control that decided it, across deliberate and unintended misinformation.
\item \textbf{A descriptive account of where harm and deciding controls appear,} with the selection effects that shape it stated beside each finding, and an attack-chain analysis of impersonation.
\item \textbf{Defenses, legal coverage and research priorities organized by mechanism,} including a testable hypothesis about the relative influence of procedure and detection.
\end{enumerate}

\section{Related work}\label{sec:related}

\subsection{Taxonomies and incident resources}\label{sec:priortax}
Existing resources describe AI misuse from several angles, but none of those compared in Table~\ref{tab:priortax} codes the control that decided an incident. \citet{marchal2024misuse} come closest to our approach: they coded about 200 media-reported misuse incidents by tactic and found that manipulation of human likeness and falsification of evidence underlie the most prevalent ones. \citet{ferrara2024genai} organizes nefarious applications by harm and intent, \citet{shelby2023harms} scope sociotechnical harms, and the AI Risk Repository classifies risks by entity, intent and timing \citep{slattery2024repository}. The AI Incident Database catalogs failures by system and report \citep{mcgregor2021aiid}, and several recent studies analyze such incidents at scale. \citet{li2025closer} code 499 generative-AI incidents for harms, sociotechnical failure modes and affected stakeholders, and \citet{hadan2025responsible} code 202 privacy and ethics incidents for causes, responsible entities and consequences, including sanctions and corrections. \citet{bogucka2026identity} extract the identity categories of 1,513 harmed subjects from 1,200 incidents and find that harm is amplified at specific intersections, among them adolescent girls. \citet{demiguel2026quiet} trace workplace incidents to mismatches between the traits of AI systems and those that workers prefer. On the question of response, \citet{popchanovska2026responses} use a language model to classify the responses reported in 6,893 of 9,705 entries from three incident repositories, each represented by one media article. Their taxonomy describes which types of response occur across AI incidents in general, whereas ours records, for each misinformation incident, which intervention decided the outcome. The Political Deepfakes Incidents Database collects politically salient synthetic media with researcher-coded descriptors \citep{walker2024pdid}. For synthetic media, \citet{paris2019cheapfakes} place deepfakes and cheap fakes on one spectrum, and \citet{pawelec2022deepfakes} analyzes deepfakes used for disinformation, hate speech and deflecting blame. Taxonomies developed for language models classify risks and model behavior, not incidents \citep{weidinger2022taxonomy,huang2025survey}.

Our study differs from this work in two respects. The first concerns scope. Taxonomies of misuse tend to exclude unintended failure: \citet{marchal2024misuse} omit hallucination and mention the liar's dividend only as a consequence of misuse. Incident studies include unintended failure but classify it by harm, cause or harmed party rather than by the false belief it creates. The second concerns the treatment of response. Consequences such as fines or product changes have been coded \citep{hadan2025responsible}, but, to our knowledge, no study has systematically recorded which intervention ended a given deception or limited its harm. Without that information, a corpus can show what went wrong but offers little evidence about what helped. With fewer incidents than \citet{li2025closer}, \citet{hadan2025responsible} and \citet{bogucka2026identity}, our corpus trades breadth for sourced detail on outcomes and controls.

\begin{table}[t]
\small
\caption{Prior taxonomies and incident resources compared with this study. The last two columns state whether individual incidents are coded for their outcome or consequences and for the control that decided them.}\label{tab:priortax}
\begin{tabularx}{\linewidth}{@{}L{3.5cm}YL{4.3cm}L{1.45cm}L{1.4cm}@{}}
\toprule
\textbf{Work} & \textbf{Unit and sample} & \textbf{Main axes} & \textbf{Outcome} & \textbf{Control} \\
\midrule
\citet{marchal2024misuse} & About 200 media reports, 2023--2024 & Misuse tactics, goals, actors & No & No \\
\citet{ferrara2024genai} & Conceptual & Harm type, intent & No & No \\
\citet{shelby2023harms} & Scoping review & Sociotechnical harm categories & No & No \\
\citet{slattery2024repository} & Risks from published frameworks & Entity, intent, timing; domain & No & No \\
\citet{mcgregor2021aiid} & Submitted incident reports, all AI & System, report, harm & Narrative & No \\
\citet{paris2019cheapfakes} & Historical cases & Technical sophistication & No & No \\
\citet{martin2023influence} & 103 state influence efforts, 2011--2021 & Actor, target, campaign features & No & No \\
\citet{walker2024pdid} & Political deepfakes, mainly US & Content, context, political descriptors & No & No \\
\citet{li2025closer} & 499 generative-AI incidents & Harms, failure modes, stakeholders & Harm type & No \\
\citet{hadan2025responsible} & 202 privacy and ethics incidents, 2023--2024 & Lifecycle stage, cause, responsible entity & Yes & No \\
\citet{bogucka2026identity} & 1,200 AI incidents (5,300 reports) & Identity of harmed subjects & Harm type & No \\
\citet{popchanovska2026responses} & 9,705 entries from three AI incident repositories, 6,893 classified & Type of response & No & Response type \\
\rowcolor{linkblue!7} \textbf{This study} & \textbf{\NInc{} sourced incidents, 2022--2026} & \textbf{What is false, who intends it} & \textbf{Yes} & \textbf{Yes} \\
\bottomrule
\end{tabularx}
\end{table}

\subsection{Capability, confabulation and liability}
Experiments have established the persuasive capability of the technology. Tweets written by GPT-3 were judged more credible than tweets written by humans \citep{spitale2023gpt3}, and the propaganda it generated was nearly as persuasive as real propaganda \citep{goldstein2024persuasive}. Earlier studies considered whether AI is ``virtuous or vicious'' in the misinformation ecosystem \citep{baptista2023role}, its likely use on fringe networks \citep{barbaro2023gab}, and the dual role of language models as generators and detectors of fake news \citep{sallami2024deception}. Safeguards built into language models can also be bypassed with jailbreak prompts, which could be used to produce misinformation \citep{tshimula2024jailbreak}. A review of psychological profiling in cybersecurity discusses a related risk, persuasive phishing messages tailored to specific individuals \citep{tshimula2024profiling}. Models also err in normal operation: general-purpose models hallucinate frequently on questions about US federal cases \citep{dahl2024fictions}, and legal research tools marketed as hallucination-free still give incorrect or misgrounded answers \citep{magesh2025free}.

\citet{farquhar2024semantic} use \emph{confabulation} for arbitrary and incorrect generations. We extend the term from individual generations to incidents, and we recognize that when a professional adopts the output, human negligence contributes to the failure. On liability, \citet{volokh2023libel} analyzes defamation by language models under US law, and \citet{henderson2023liability} argue that exposure depends on system design.

\subsection{Detection and human perception}
Detection research has three branches \citep{aimeur2023fake}: forensics asks whether a file is synthetic; provenance asks where it came from, as in Content Credentials \citep{c2pa}; and context analysis asks who shares it and how. Text classifiers trained to recognize fake news perform unevenly across datasets and languages and lose accuracy under adversarial attack \citep{sallami2023hype}. Open-source deepfake detectors lose about half their area under the curve (AUC) on material that circulated in 2024 compared with academic benchmarks \citep{chandra2025deepfakeeval}, and benchmarks for spoofed speech now include adversarial attacks \citep{wang2026asvspoof}. Human judgment does not perform substantially better. In a study that recruited 3,002 participants in the US, Germany and China, accuracy was below 50\% for images and never above 60\% for other media \citep{frank2024representative}, and training helps little \citep{mai2023speech,bray2023faces}. When tested on cloned voices, listeners judged a clone to be the same person as the original in about 80\% of cases and recognized AI-generated voices as synthetic only about 60\% of the time \citep{barrington2025voice}. Alternatives to detection act earlier, through challenge-response tests in live calls \citep{mittal2024gotcha}, perturbations that impede voice cloning \citep{yu2023antifake}, and other prevention and user-side measures \citep{sallami2025beyond,bensalem2022nudges}.

AI-enabled impersonation also belongs to social engineering, which has a longer research history. Scams exploit authority, urgency and distraction \citep{stajano2011scam}. In 2024 the FBI recorded losses of about US\$2.77~billion from business email compromise alone \citep{fbi2025ic3}. Deepfakes alter one step of these attacks, namely the convincing presentation of a trusted person. Section~\ref{sec:threat} develops this view.

\subsection{Denial and generalized skepticism}\label{sec:liar}
\citet{chesney2019deepfakes} predicted a liar's dividend: as fakes become common, real evidence becomes easier to deny. Survey experiments with more than 15,000 US adults find that false claims of misinformation help politicians against text-based scandal reports but are largely ineffective against video \citep{schiff2025liar}. Observational work shows the practice in use, as real media from the Russian invasion of Ukraine were labeled fake \citep{twomey2023deepfakes}.

We distinguish three phenomena that the literature often conflates. In the \emph{liar's dividend} proper, an interested party benefits from a false claim of fakery. An \emph{automated verdict} of fakery arises when a detector or chatbot calls authentic content synthetic, whether or not anyone benefits. \emph{Generalized skepticism} requires no denier: deepfakes left viewers uncertain more often than misled \citep{vaccari2020deepfakes}; telling people about deepfakes led them to doubt real videos without improving detection \citep{ss_ternovski2022negative}; and warnings, fact-checks and literacy tips can lower the credibility of accurate news \citep{ss_vandermeer2023spillover,ss_hoes2024prominent}. Partisanship shapes receptivity, since people often mistook authentic videos for deepfakes when these showed a scandal in their own party \citep{ss_barari2025deepfakes}.

\subsection{Evidence for limited aggregate effects}\label{sec:prevalence}
A substantial literature doubts that generative AI has changed the information environment. \citet{simon2023reloaded} argue that demand, not supply, limits misinformation. Prevalence studies support them on volume: simple context manipulation still made up most of the image manipulations that fact-checkers recorded in late 2023 \citep{dufour2024ammeba}; AI content was a small share of political WhatsApp material in India \citep{garimella2024prevalent}; and in a database of 78 election uses of AI, half showed no deceptive intent \citep{kapoor2024deepfakes}. Among 82,076 misleading posts flagged on X, AI-generated items were judged less harmful, though more likely to go viral \citep{drolsbach2025characterizing}.

Research on elections supports a similar conclusion. A review of the 2024 cycle found no evidence that AI-enabled disinformation measurably altered a result, while stressing how little behavioral data exists \citep{ps_stockwell2024cetas}. Another concluded that the large effects predicted for generative AI did not occur \citep{ps_simon2025dontpanic}. \citet{denadal2024} argue that the claim that an audio deepfake swung Slovakia's 2023 election overlooks context. Political science would predict such small effects: the best estimate of the average persuasive effect of campaign contact in US general elections is zero \citep{ps_kalla2018minimal}, and microtargeting added nothing distinguishable to GPT-4-written messages \citep{ps_hackenburg2024microtargeting}. Exposure to false content concentrates in a narrow, motivated fringe \citep{ss_budak2024misunderstanding,ss_guess2019less,eady2023exposure}, and engagement does not equal belief \citep{ss_altay2023misinformation}. A political deepfake lowered attitudes toward the politician it depicted but, without microtargeting, not toward his party \citep{ss_dobber2021microtargeted}. Early coverage nonetheless framed deepfakes through worst-case scenarios \citep{ss_wahljorgensen2021conjecturing}, at a time when most were pornographic \citep{ss_maddocks2020deepfake}.

We take this literature as our starting point. If aggregate effects are modest, it becomes more productive to ask where, and through which mechanisms, documented harm concentrates.

\section{Materials and methods}\label{sec:methods}

\subsection{Scope}\label{sec:definitions}
We follow \citet{wardle2017information} in distinguishing misinformation (false, without intent to harm), disinformation (false, with intent) and malinformation (genuine, used to harm), and use \emph{misinformation} as the umbrella term for false content, whether or not anyone intends harm. Confabulation constitutes misinformation in the narrow sense, produced by a system. Fabrication and impersonation by a human producer typically count as disinformation, as does denial by an interested party.

Two categories of incident extend the usual meaning of misinformation. Impersonation fraud typically deceives a single decision-maker rather than a public. Intimate-image abuse harms the person depicted even when every viewer recognizes the image as synthetic, and we understand it as image-based sexual abuse. We include both because they rely on the same generative capabilities and fall under some of the same legal instruments. For transparency, we record for every incident whether its harm depends on anyone believing the content, and report how the results change when we remove these categories.

\subsection{Search and sources}
We built the corpus in two searches covering incidents from January 1, 2022, onward. The first ended on December 17, 2026, and had two parts divided by topic. One part covered war, elections, influence operations and crises, and the other covered enterprise, individuals, legal processes, AI products and denial. The AI Incident Database and the OECD AI Incidents Monitor supplied leads but not evidence. Evidence came from fact-checking organizations, research groups that investigate influence operations, court records, regulators, governments, company disclosures and news reports. Cases outside North America and Europe were sought deliberately. This search supplied \NFirst{} counted incidents.

The second, targeted search ended on December 22, 2026. Reading the first \NFirst{} incidents showed where the corpus was thin: the year 2026, denial, regions outside North America and Europe, sources in other languages, and attacks that failed. We searched for those cases specifically, applied the same inclusion criteria, and added \NSecond{} incidents (labels beginning with N in Appendix~\ref{app:incidents}). Because we chose these cases to fill gaps, the frequencies of regions, years and mechanisms in the combined corpus partly reflect that choice. Appendix~\ref{app:sens} therefore reports the counts for the first search alone. The evidence remains mainly in English: \NSrcNonEnglish{} of the \NSrcURL{} source links recorded for counted incidents lead to pages in one of \nw{\NLanguages} other languages.

Consistent with purposive sampling, the search proceeded iteratively, and the incidents already identified informed successive queries. We did not record the number of queries and screened leads and therefore report no screening flow. Transparency operates instead at the level of the incident: we release the sources supporting each inclusion decision with the corpus, and Appendix~\ref{app:changes} lists, with reasons, the prominent leads that did not meet the criteria.

\subsection{Inclusion criteria}
We include an incident if it meets four conditions.
\begin{enumerate}[itemsep=2pt,topsep=4pt]
\item \emph{AI involvement.} Generative AI produced or materially altered the false content, or was invoked to discredit authentic content.
\item \emph{Exposure or decision.} The content reached a public or was put before someone with a decision to make, such as a payment, a filing or a publication.
\item \emph{Evidence.} The core facts rest on one primary source (a ruling, an official statement, a company disclosure) or on two independent credible reports that were opened and read. Incidents that meet this only in part, for example because they rest on secondary reports of a single primary source, because a detail has a single source or because a primary document could not be opened, remain in the corpus but are marked \emph{partly checked} (\VerPartly{} of \NInc{}). This status describes how well an incident is sourced. Allegations in pending litigation remain allegations even when the court record itself was read.
\item \emph{Period.} The incident first occurred within the period that the searches cover.
\end{enumerate}

We exclude four types of case: labeled satire that was not passed off as real; synthetic speech that the person depicted had consented to and that was disclosed; incidents reported by neither mainstream media nor official records; and incidents in which sources allege AI involvement without establishing it. On the last point we apply a \emph{symmetric evidence rule}. A denial by the person depicted, or by their party or government, does not establish that AI made the content, just as a politician's word does not prove a recording fake. Conventional editing, game footage and miscaptioned media are not AI incidents even when they circulate alongside AI fakes \citep{paris2019cheapfakes}. In mixed episodes we code only the generative part.

These criteria have two consequences for the interpretation of every result. First, \emph{a fake that was stopped before anyone saw it cannot enter the corpus}, so this design cannot observe successful early detection. An attack that reached its target and failed can enter, but only if it was disclosed or reported. Second, most scams and abuse aimed at private people never receive individual reports. The unrecorded harm probably reaches a substantial scale: fraud reaches about one in eighteen cognitively intact older adults in the United States each year \citep{ss_burnes2017prevalence}. In a survey across ten countries, 2.2\% of respondents reported being victims of deepfake pornography \citep{ss_umbach2024nonconsensual}.

\subsection{Boundary cases}\label{sec:contested}
A further \nw{\NExcl} incidents appear in the dataset but not in the counts. The first, a labeled satire, showed a fake Javier Milei and was posted by a rival campaign in Argentina in 2023 \citep{context2023argentina}. The second contains consented speech, the jailed Imran Khan's address in a cloned and labeled voice \citep{dawn2023khan}. In five the AI origin remains contested or unestablished: audio attributed to Terry Gou in Taiwan, which Microsoft calls only ``suspected'' AI \citep{microsoft2024mtac}; an Imran Khan ``boycott'' message \citep{boom2024khan}; audio of the Philippine president ordering military action \citep{star2024marcos}; videos of Moldova's president \citep{digi24_2023sandu}; and the airline chatbot in \emph{Moffatt v.\ Air Canada}, which the tribunal did not describe as generative and which a later commentary reports was not \citep{sookman2024moffatt}. Adding them back leaves the main patterns in place (Appendix~\ref{app:sens}).

The strength of the evidence varies across the counted incidents, and we record it for each. Where the sources qualify the role of generative AI or the authenticity of the material, we retain their qualifications. Six cases illustrate this. The court in \emph{Ayinde} could not determine whether AI was used, although in the companion case the client admitted it \citep{ayinde2025}. Two images, the Pentagon explosion and an arrest photograph altered and posted by the White House, are described in the sources only as probably AI-made. In the fabricated audio of a Slovak party leader and a journalist, released two days before the 2023 election, a fact-checker identified signs of AI generation \citep{vsquare2023slovakia}. A data analyst confirmed that the recording was inauthentic but could not say how it had been made, and a Bellingcat researcher noted that no reliable detection tool existed \citep{ipi2023slovakia}. Deloitte disclosed that it had used a generative model for a report with invented references, but the sources do not record an admission that the model invented them. In the Tamil Nadu denial case only one of two recordings was judged authentic.

\subsection{What was recorded for each incident}\label{sec:codebook}
We code by incident, a bounded episode. Linked items that share a target, a producer and a period count as one. The corpus includes \nw{\NAgg} aggregates, which describe a pattern or several operations, such as the court filings collected in one database. We coded every incident with the same set of questions (Table~\ref{tab:codebook}). The mechanism categories evolved during coding, and Section~\ref{sec:taxonomy} reports the result. Two other variables need explanation. The \emph{measured outcome} records the best-documented consequence and counts money as lost only if victims actually transferred it. Falls in market value, damages claimed and fines are recorded but do not count as losses. The harm category \emph{financial} extends further and also covers changes in market value and costs or repayments that were ordered or agreed, but not penalties on the producer. We record separately whether an incident was a fraud aimed at money, so a fraud with no reported loss does not count as financial harm. We mark losses claimed only in litigation as alleged and do not count them. The \emph{deciding control} denotes the intervention that, according to the sources, stopped the deception, limited its harm or formally rejected the false content. A sanction therefore counts when a court, tribunal, regulator or professional body imposed it for use of the false content in the matter before it. We record separately any public denial or warning by the person depicted, their office or an official body. It counts as a deciding control only if a source reports that it contributed to removal, to a correction, to an end to the spread or to limiting the harm. A pending or unsuccessful lawsuit does not count, nor does a complaint with no documented effect or an arrest or prosecution that followed completed harm. Criminal sentences for intimate-image abuse therefore fall outside the count of controls and appear separately in the text.

\begin{table}[t]
\small
\caption{The coding scheme, as questions asked of every incident, with one incident worked through. An incident may have several answers to the questions on mechanism, harm, harmed party and control.}\label{tab:codebook}
\renewcommand{\arraystretch}{1.12}
\begin{tabularx}{\linewidth}{@{}L{4.6cm}YL{4.5cm}@{}}
\toprule
\textbf{Question} & \textbf{Possible answers} & \textbf{Example: Arup, 2024} \\
\midrule
\blockrow{3}{What happened}
What is false? (mechanism) & Scene, speaker, system's statement, or claim of fakery; subtypes in Figure~\ref{fig:taxonomy} & The speaker: a real person impersonated \\
In what medium? & Text, image, audio, video, several & Several (messages, video call) \\
In what setting? & One of nine domains, from elections to courts & Enterprise and markets \\
Where was the target? & Country or territory, and world region & Hong Kong, East Asia \\
\addlinespace[4pt]
\blockrow{3}{Who was behind it}
What kind of producer? & State-linked, campaign, criminal, commercial, individual, AI system, unknown & Criminal \\
How firm is the attribution? & Official, assessed by researchers, reported by media, none & Official \\
Did it cross a border? & Yes, no, unknown & Unknown \\
\addlinespace[4pt]
\blockrow{3}{What it did}
What was the measured outcome? & Best-documented consequence, with its source & HK\$200~million in 15 transfers \\
What kind of harm? & Financial, legal, reputational, democratic, safety, epistemic, none realized & Financial \\
Who was harmed? & Person depicted, deceived audience, organization, institution & Organization \\
Does the harm require belief? & Yes, no, unclear & Yes \\
Was it a fraud aimed at money? & Yes, no, unclear & Yes \\
\addlinespace[4pt]
\blockrow{3}{What decided it}
Which control ended it, limited harm or rejected the false content? & Eight groups, from fact-check to bank freeze; none reported; unknown & None reported \\
Was the falsehood publicly rejected or corrected? & Yes, no & Yes \\
\addlinespace[4pt]
\blockrow{3}{How well we know}
How strong is the evidence? & Checked, partly checked & Checked (two reports) \\
Is the harm stated or inferred? & Stated by a source, inferred by the coder & Stated by a source \\
\bottomrule
\end{tabularx}
\end{table}

\subsection{Validation and analysis}\label{sec:reliability}
Three features of the design support the transparency of the coding. A written rule governs each category, we release every coded incident with its sources, and Appendix~\ref{app:changes} documents all changes made after the first coding. Nine alternative specifications test the sensitivity of the results to coding and inclusion decisions (Appendix~\ref{app:sens}). Given the purposive sample, we report descriptive counts and conduct no inferential tests.

One incident received two codings during the first search. The two codings assigned the same mechanism, medium and region but different producers, domains and numbers of forensic assessments, and we retained the version supported by the more complete primary sources. The statement on the use of generative AI at the end of the article describes how the first codes were assigned. We subsequently validated the codes of all 99 documented incidents, including the seven boundary cases.

\section{Results}\label{sec:results}
Sections~\ref{sec:taxonomy} and~\ref{sec:record} address RQ1, Sections~\ref{sec:fab} to~\ref{sec:scale} address RQ2, and Section~\ref{sec:controls} addresses RQ3, which Section~\ref{sec:threat} pursues for targeted impersonation.

\subsection{Four mechanisms, each with distinct subtypes}\label{sec:taxonomy}
\begin{figure}[t]
\includegraphics{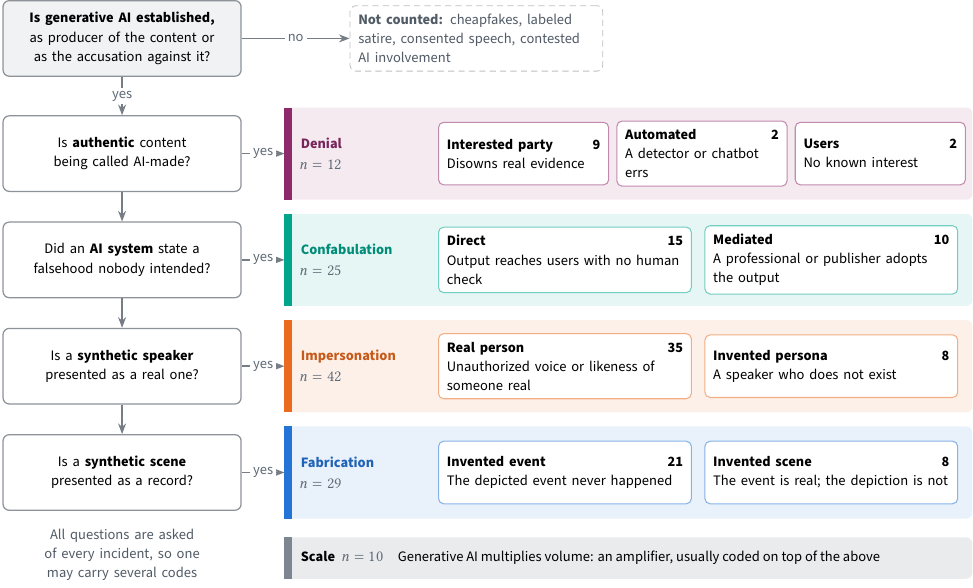}
\caption{The taxonomy as a coding procedure. After an entry test, four questions are asked of every incident, and each ``yes'' assigns a mechanism and one or more of its subtypes. Incidents coded for scale alone receive no mechanism. Numbers are counted incidents ($N=\NInc$). Because an incident can carry several codes, the numbers sum to more than $N$.}\label{fig:taxonomy}
\end{figure}

In answer to RQ1, all incidents except those coded for scale alone fall under four mechanisms, each of which required subtypes. We began with these four, defined by what is false and who intends it. Coding exposed cases that these definitions could not accommodate, and we refined each mechanism accordingly (Figure~\ref{fig:taxonomy}). With the second search, we applied the scheme to cases that had not informed its development, although they were selected to fill gaps in the first search and not at random. The four mechanisms accommodated all \NSecond{} additional incidents. Two denials by ordinary users corresponded to neither existing subtype and led us to introduce a third.

\paragraph{Fabrication} Fabrication uses synthetic media to depict, in the form of a record, a scene that was never recorded. Our initial definition required that the event had not occurred, which excluded synthetic scenes of events that had, such as the aftermath of the 2025 Myanmar earthquake \citep{aap2025myanmar} or the capture of Nicol\'as Maduro \citep{euronews2026maduro}. We therefore separate the \emph{invented event} from the \emph{invented scene}. In the second, a real event acquires false evidence. Synthetic speech counts as an invented event only if it reports a specific event or decision that did not happen, or if someone passes it off as a private or leaked recording of a conversation that never took place. Endorsements, opinions, policy positions, conditional threats and sales claims remain impersonation alone.

\paragraph{Impersonation} Impersonation uses a synthetic likeness or voice, presented as a real person, to influence an audience or a target. We call this person the speaker, even in a still image. The speaker may be a \emph{real person}, living or dead, who has not consented, or an \emph{invented persona} with no real referent, such as avatars posing as American ``pan-Africanists'' \citep{vice2023burkina} or presenters on a fictitious news channel \citep{therecord2023wolf}. Consent, together with disclosure, marks the boundary of the category: a cloned voice of Imran Khan that delivered words he had written, and that was labeled as synthetic, falls outside it. Intimate deepfakes use a person's likeness, but not to influence an audience in that person's name, and the depicted act did not occur. We therefore code them as fabrication only, whether or not viewers take the image as a record.

\paragraph{Confabulation} Confabulation is a false statement that an AI system produces in normal operation and that no human intended. In the \emph{direct} form the output reaches users unchecked, often under a platform's or publisher's name. In the \emph{mediated} form a professional or publisher adopts it and bears responsibility, so the incident also reflects a failure of human verification.

\paragraph{Denial} Denial discredits authentic content as AI-made. An \emph{interested party} may make the claim, a detector or chatbot may issue an \emph{automated verdict}, or \emph{users} with no known interest may spread it. An automated verdict also constitutes a system's false statement, so we code it as confabulation as well. We code denial only when a source independent of the parties has established authenticity. The rule admits only denials that independent evidence contradicts, so we speak of denial \emph{attempts}. Denials of content that was never authenticated cannot be observed with this design.

\paragraph{Scale and a candidate mechanism} Generative AI also multiplies volume. We treat scale as an amplifier, coded in addition to a mechanism, or alone where only volume was reported. Input poisoning, in which an actor seeds the web so that chatbots repeat its narratives, offers a further candidate mechanism, but the evidence for it remains disputed. One audit found that leading chatbots repeated narratives of the pro-Kremlin Pravda network 33\% of the time \citep{meduza2025pravda}. An independent one found support for Kremlin disinformation in 5\% of 416 responses, and attributed it to gaps in the available information \citep{alyukov2025grooming}. We code that case as confabulation with scale.

\subsection{Mechanisms concentrate in different settings}\label{sec:record}
\begin{figure}[t]
\includegraphics[width=\linewidth]{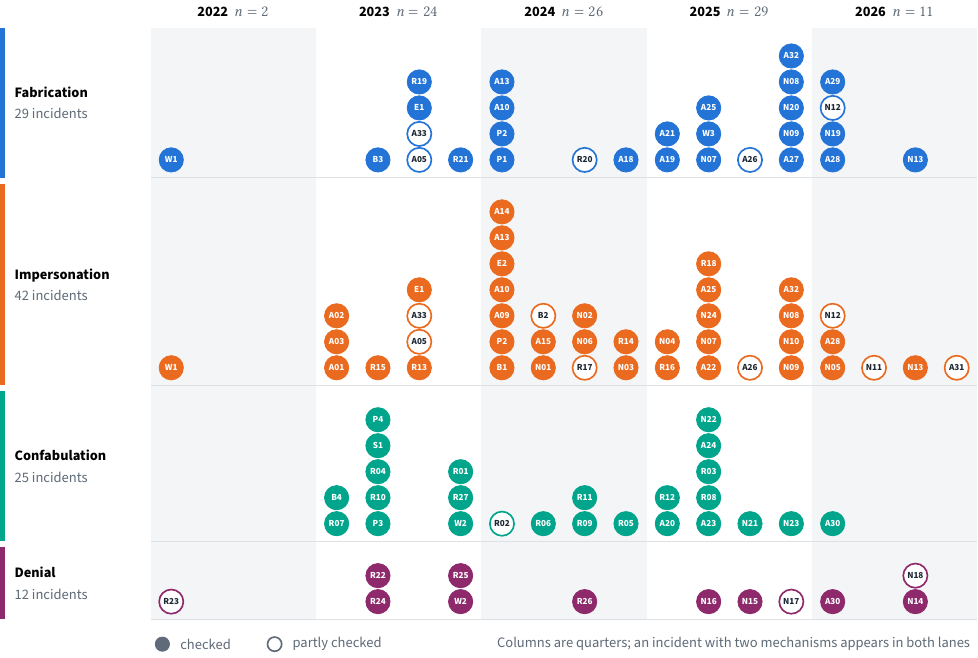}
\caption{Documented incidents by mechanism and quarter of first occurrence, 2022--2026. Each disc represents one incident, and labels refer to the list in Appendix~\ref{app:incidents}. Filled discs meet the evidence standard in full. Open discs mark incidents that rest, in whole or in part, on a single source or for which a primary document could not be opened. Two influence-operation reports coded for scale alone are not shown but are included in the yearly totals.}\label{fig:timeline}
\end{figure}

The corpus contains \NInc{} counted incidents (Figure~\ref{fig:timeline}), of which \NMultiMech{} carry more than one code. Impersonation forms the largest group (\FamI), followed by fabrication (\FamF), confabulation (\FamC) and denial (\FamD), and \FamS{} incidents carry the code for scale. The gap between the first two depends on a coding rule: if invented personas counted as fabrication, as four of them did in the first coding, the two would be level (35 each). Counts for 2026 are lower, as one would expect given the time that reporting, fact-checking and litigation require.

\begin{figure}[t]
\includegraphics{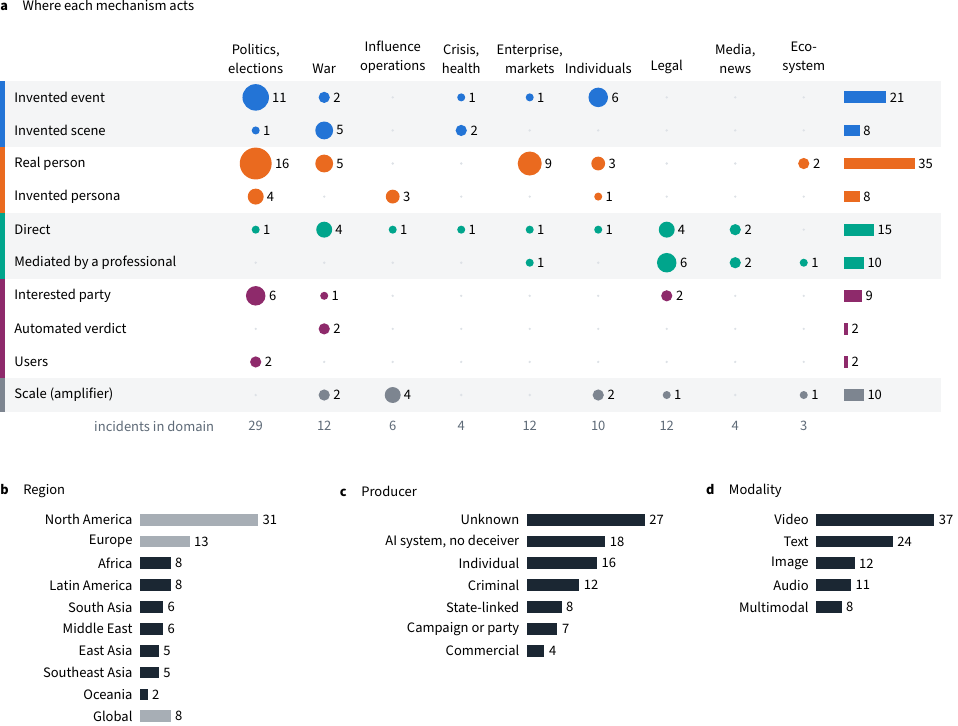}
\caption{Composition of the corpus ($N=\NInc$). \textbf{a}, Subtypes by setting; disc area scales with the number of incidents, and bars give subtype totals. \textbf{b}, Region of the target; dark bars are regions outside North America and Europe. \textbf{c}, Producer. \textbf{d}, Medium. Counts describe documented incidents, not prevalence.}\label{fig:landscape}
\end{figure}

The distribution across settings differs by mechanism (Figure~\ref{fig:landscape}). Impersonation appears in \IinPol{} of the \DomPoliticsElections{} political incidents. Confabulation accounts for \CinLegal{} of \DomLegal{} legal incidents and all \CinMedia{} in news products. War and geopolitics shows the most varied mix of mechanisms. Of all incidents, \NOutsideWest{} had targets in regions outside North America and Europe, not counting those with a global target. In \ActUnknown{} incidents the sources do not identify the producer, which in denial means the party that made the claim of fakery. In \ActAiSystem{} we record an AI system itself as the producer. These concentrations partly reflect where the search looked and who publishes: courts publish their decisions, which inflates the counts of confabulation and courtroom denial.

In most incidents (\BeliefYes{}), the harm depends on someone believing the content. In \nw{\BeliefNo} it does not: five cases of intimate-image abuse, one openly synthetic endorsement and one market reaction to a product error. In the remaining \nw{\BeliefUnclear} the sources leave it unclear. The deceived audience was the harmed party recorded most often (\HarmedDeceivedAudience{} incidents), followed by the person depicted (\HarmedDepictedPerson), organizations (\HarmedOrganisation) and institutions (\HarmedInstitution{}). An incident can have more than one. A source stated the harm in \HarmBasisSourceStated{} incidents and we inferred it in \HarmBasisInferred{}, while in \nw{\HarmNoneRealized} failed attacks no harm was realized. We therefore treat harm categories as descriptions of what was at stake, not as measured effects. Table~\ref{tab:harm} in Appendix~\ref{app:sens} reports harm by mechanism and separates stated from inferred harm. We inferred every harm recorded for denial.

These patterns hold under most alternative choices (Appendix~\ref{app:sens}), with four exceptions. The order of fabrication and confabulation depends on these choices: the two occur equally often among fully checked incidents (\SensCheckedF{} each), after removal of harm that does not require belief (\SensNoBeliefNoF{} each) and in the first search alone (\SensFirstF{} each). Without fraud and intimate-image abuse, the lead of impersonation (\SensNoFraudNciiI) over confabulation (\SensNoFraudNciiC) and fabrication (\SensNoFraudNciiF) shrinks. Without campaign content whose audience may have known it was synthetic, political impersonation falls from \IinPol{} to \SensNoAwarePolI{}. In the first search alone, political incidents make up a smaller part of the corpus (\SensFirstPol{} of \SensFirstN, against \SensPrimaryPol{} of \SensPrimaryN) and denial appears less often (\SensFirstD, against \SensPrimaryD). Under every choice, impersonation remains the most frequent mechanism and denial the least. Removing the two images of only probable AI origin changes no count by more than two.

\subsection{Fabrication: wide exposure and frequent rebuttal}\label{sec:fab}
Where sources report timing, the most viewed fabrications were rebutted or removed within hours or days, and no source attributes a lasting market, military or electoral outcome to one. The Pentagon image affected prices for minutes, and a fake surrender by President Zelensky was removed and rebutted the same day \citep{techcrunch2022zelensky}. Rebuttal does not always precede uptake, however, as one impersonation illustrates. During the India--Pakistan hostilities of May 2025, a lip-synced deepfake of Pakistan's military spokesman ``admitting'' the loss of jets was shared nearly 700,000 times. Several Indian news outlets quoted it, and two of them later deleted their reports \citep{bellingcat2025pakistan}. In December 2025, a synthetic television report of a coup in France drew at least 12 million Facebook views, and an African head of state wrote to President Macron in alarm. Facebook declined to remove the report. The video's young creator, in Burkina Faso, took it down after a newspaper called \citep{siecle2025coup,heise2025coup}. Rapid rebuttal does not necessarily determine what people continue to believe, since corrections often fail to remove reliance on misinformation \citep{lewandowsky2012misinformation}. The source of a correction also matters. In experiments on a rumor about US health care reform, a rebuttal from a politician speaking against their own political interests could, under some conditions, make people more willing to reject the rumor, whatever their own politics \citep{berinsky2017rumors}.

\paragraph{False evidence of true events} Some fabrications supply false evidence of events that did occur. Of the \nw{\RefFScene} invented scenes, seven concern wars or disasters. After the Myanmar earthquake, a synthetic clip of a chasm in a road drew over 1.7 million views \citep{aap2025myanmar}. After the fall of El Fasher in Sudan, a synthetic ``atrocity'' clip exceeded 30 million, according to one source \citep{misbar2025sudan}. A synthetic image of Maduro's capture drew 4.6 million \citep{euronews2026maduro}. In each case the event was real but the footage was not. After Hurricane Helene, a US party official who had learned that such an image was synthetic kept it online because it was emblematic \citep{nbc2024helene}. We call this a \emph{true-in-spirit} defense, since it concedes the fabrication but treats it as immaterial. The eighth scene came from a government. In January 2026, the White House posted a photograph of an arrested protester, altered, probably with AI, to show her crying, about 30 minutes after the authentic version had appeared. A spokesman called it a ``meme'' \citep{cbs2026arrest,intercept2026arrest}.

\paragraph{Intimate-image abuse} Among fabrications, the clearest documented harm to individuals came from intimate deepfakes. Fifteen minors in Almendralejo, Spain, were sentenced to probation for synthetic nude images of 20 girls \citep{olivepress2024almendralejo,scottishlegal2024almendralejo}. Prosecutors in Lancaster County, Pennsylvania, identified 60 victims, all female, in a case centered on one school, and charged two juveniles. The state later amended its reporting law \citep{lancasterda2024,lancasterda2026law}. In South Korea about 80\% of those arrested over such material in 2024 were teenagers, and possession and viewing were criminalized \citep{cbs2024korea}. One image of Taylor Swift was seen some 47 million times in about 17 hours \citep{aljazeera2024swift}, while other outlets reported 27 million \citep{nbc2024swift} or 45 million \citep{popsci2024swift}. In the cases from Spain and Pennsylvania and in that of Swift, every victim identified was a woman or girl. Demand shows the same asymmetry: on one marketplace for AI-generated content, 289 of 323 bounty requests for deepfakes of real people targeted women \citep{ghosh2026marketplace}. At the end of 2025 the capability moved into a mainstream product, when users of X had the chatbot Grok alter photographs to undress women and, in some instances, children. Indonesia and Malaysia temporarily blocked the service, and the United Kingdom's regulator opened an investigation \citep{pbs2026grok,npr2026grok}. In all five incidents, any response from platforms, courts or regulators came after the harm.

\subsection{Impersonation: realized financial losses}\label{sec:impersonation}
\paragraph{Targeted fraud} Leaving aside penalties, costs imposed by courts and one partial refund of a consulting fee, every realized financial loss in the corpus came from impersonation. The pattern fits the structure of such fraud, which usually requires someone who appears to ask for the payment. Arup lost HK\$200~million in one event \citep{fortune2024arup}. A Hong Kong syndicate whose members appeared on video as non-existent women took more than HK\$360~million from many victims in about a year \citep{decrypt2024hk,therecord2024hk}. In China, a businessman from Fuzhou sent 4.3~million yuan to a face-swapped ``friend,'' and police in Baotou and the bank halted 3.37~million of it \citep{chinadaily2023baotou}. A cloned voice of Italy's defense minister reportedly obtained nearly \texteuro{}1~million, which was later frozen \citep{euronews2025crosetto,cyprusmail2025crosetto}. A finance director in Singapore transferred more than US\$499{,}000 after a video call with deepfaked executives. The director alerted the bank when asked for more, and police recovered the full amount \citep{spf2025deepfake}. A business owner in the Swiss canton of Schwyz sent several million francs to an account in Asia at the request of a familiar voice, and discovered the fraud only after paying \citep{srf2026schwyz,bacs2026ceo}. These sums mix single events and aggregates and should not be added. The roughly US\$100~billion fall in Alphabet's value after an error in a chatbot launch \citep{npr2023bard} does not count among them, because it reflected a market movement and involved no transfer. In most of the fraud cases, one person or a few people faced a decision and no content circulated publicly.

\paragraph{Attempts that failed} Six impersonations either are known to have failed or have no reported success, and in \nw{\NTargetStop} of them the targets themselves recognized the attack. Ferrari's executive asked a personal question \citep{fortune2024ferrari}. A LastPass employee ignored voice messages from the ``chief executive'' because they arrived on an unusual channel and pressed for urgency \citep{bleeping2024lastpass}. Employees of Wiz noticed that a voice cloned from a conference talk did not sound like their chief executive in daily life \citep{techcrunch2024wiz}. US Senator Ben Cardin and his staff ended a video call with a double of Ukraine's former foreign minister when the questions were no longer in character \citep{nbc2024cardin,ap2024cardin}. Three of these accounts rest on statements by the targets or their institutions, whereas the Ferrari account rests on people familiar with the episode, and the company declined to comment.

\paragraph{Use of public figures' likenesses} Other impersonations addressed a wide audience, some to defraud it and others to deliver political messages. A deepfake of the British consumer journalist Martin Lewis promoted a fraudulent investment scheme until Meta removed it \citep{mse2023lewis,techcrunch2023lewis}. His organization reports that his was the identity most used in scam ads reported to Action Fraud in 2024 \citep{mse2026lewis}. In Brazil, ads with deepfakes of Gisele B\"undchen and other celebrities fed a scheme in which police traced more than R\$20~million in suspicious funds. Most victims lost less than R\$100 and did not report it \citep{reuters2025bundchen,sbt2025bundchen}. Reach varied widely. AI news presenters that researchers linked to a Chinese state-aligned operation drew under 300 views per video \citep{therecord2023wolf}, while a synthetic ``ordinary voter'' in Bangladesh's 2026 campaign drew more than eight million \citep{dailystar2026voters}.

\paragraph{Elections} Impersonation in elections took several forms, of which one, the false withdrawal, recurs across continents. Deepfakes showed two women candidates in Bangladesh withdrawing on or just before polling day \citep{dismislab2024withdraw,dismislab2024review}. Hours before the vote in Buenos Aires, a synthetic Mauricio Macri announced the withdrawal of his party's candidate, and the electoral tribunal ordered the posts removed \citep{tecaba2025macri,chequeado2025macri}. In Ireland, a synthetic news bulletin showed the presidential candidate Catherine Connolly withdrawing three days before an election that she won \citep{irishtimes2025connolly,edmo2026hungary}. In New Hampshire, a cloned voice of President Biden told Democrats not to vote. The Federal Communications Commission imposed a US\$6~million penalty on the consultant responsible, whom a jury acquitted of all charges \citep{nhpr2025kramer,cbsboston2025kramer}. Elsewhere, synthetic versions of dead leaders endorsed or condemned parties in Indonesia and South Africa \citep{benarnews2024suharto,ewn2026mandela}, and those of foreign celebrities and film stars did so in South Africa and India \citep{dfrlab2024sa,tnm2024ranveer,star2024bollywood}. In Hungary, the governing party's campaign chief himself posted a video in which the opposition leader announced pension cuts in words he had never spoken \citep{telex2025magyar,444hu2025magyar}. Some audiences plausibly knew that such endorsements were synthetic \citep{iss2024sa}. For them, any persuasive effect may operate through humor or shared identity rather than deception.

\subsection{Confabulation: harm without intent to deceive}\label{sec:confab}
\paragraph{Mediated by professionals} In the mediated form, the consequences that courts imposed fell on the lawyers who had filed invented content. Law offers the most precise evidence, because courts publish their decisions. In \emph{Mata v.\ Avianca} a US court fined two lawyers and their firm US\$5,000. The finding of bad faith rested on the lawyers' continued reliance on the invented cases after these had been questioned, not on the use of AI \citep{mata2023}. Other courts' responses ranged from referral and liability for costs to no sanction. In \emph{Ayinde} and \emph{Al-Haroun} the English court referred the lawyers to their regulators \citep{ayinde2025,biicl2025ayinde}. A Canadian court made counsel personally liable for costs \citep{grllp2024zhang}, a South African court referred a legal team to its professional council \citep{itweb2025northbound}, and a US court declined to sanction where bad faith was absent \citep{law2024cohen}. By December 17, 2026, one database listed 2,441 court decisions addressing invented content, 1,629 of them in the United States \citep{charlotin2026db}. This figure sets a lower bound on filings with invented content, since it includes only cases that a court noticed. The database also lists \emph{Mata} and \emph{Ayinde}, which we count individually as well, so its total should not be added to our counts. The problem extends beyond the courts. Deloitte repaid part of its fee for an Australian government report after an academic found invented references and a made-up quotation from a judgment \citep{register2025deloitte}. A syndicated newspaper reading list recommended 15 books, of which five existed \citep{gbh2025reading}. A tracker of AI content farms listed 6,032 sites in December 2026 against 49 in its first report, under a definition that has since changed \citep{newsguard2026,newsguard2023newsbots}.

\paragraph{Direct to users} In the direct form, no person reviews the output before it reaches the reader. Apple's notification summaries attributed false headlines to the BBC and the \emph{New York Times} until the feature was paused for news \citep{macrumors2024apple,techcrunch2025apple}. Google acknowledged ``odd, inaccurate or unhelpful'' search overviews and made more than a dozen fixes \citep{google2024aio}. Grok told users that ballot deadlines had passed in nine US states, which was false in all nine. The error stood for more than a week before it was corrected, and it drew a letter from five secretaries of state \citep{mnsos2024grok}. Users now also ask chatbots whether war footage is real. Asked 353 times about one synthetic airport video, Grok replied 312 times and often contradicted itself \citep{dfrlab2025grok}. After the attack at Bondi Beach in December 2025, it described verified footage of a bystander disarming a gunman as an old video that might be staged, and misidentified the man \citep{rte2025bondi,afp2025bondi}. Chatbots have also made false statements about named people. The invented harassment allegation against the law professor Jonathan Turley \citep{aba2023turley} did not reach a court. Other such statements have led to the defamation suits discussed in Section~\ref{sec:liability}.

\subsection{Denial: interested parties, automated verdicts and users}\label{sec:denialres}
All \FamD{} denial attempts were contradicted by evidence or rejected in court, at least in part. The corpus therefore documents the forms that denial takes. Interested parties made the claim in \nw{\RefDParty}, one of which also involved an automated verdict. Examples come from courtrooms, election campaigns and public office. Tesla argued that recorded statements by Elon Musk might be deepfakes, a position the judge called ``deeply troubling''; its lawyer later told the court that the company did not mean to suggest that they were \citep{fortune2023tesla,gizmodo2023tesla}. Defense counsel raised the possibility at the first trial over the January 6 attack, and the jury convicted \citep{buzzfeed2022reffitt,wusf2022reffitt}. The defendant was pardoned in January 2025 \citep{whitehouse2025pardon}. Donald Trump called a Lincoln Project advertisement and a photograph of a rally AI-made. Fact-checkers found no AI-generated footage of him in the first and confirmed that the second was authentic \citep{politifact2023lincoln,cbs2024harris,politifact2024harris}. As president, he called a video of objects thrown from a White House window AI-made, hours after his own press office had said that it showed a contractor \citep{ap2025window,time2025window}. A minister in Tamil Nadu called leaked recordings fabricated. Expert assessments found one authentic or probably authentic and were divided on the other \citep{restofworld2023ptr,tnm2023ptr}. In Nigeria, a senator was filmed telling supporters, in Yoruba, to ``kill'' members of a rival party. His office described the remark as a metaphor for defeating them at the polls, and he later said that the video was AI-made, but a fact-checker found it authentic \citep{factcheckhub2026fadahunsi,tnl2026fadahunsi}. One such claim was short-lived. When footage showed Brigitte Macron pushing her husband's face, the \'Elys\'ee reportedly first suggested that it was synthetic, then confirmed the next day that it was authentic \citep{npr2025macron,rte2025macron}.

In \nw{\RefDAutomated} incidents a machine supplied the verdict. In October 2023 a free detector labeled an authentic photograph released by Israel's government as AI-generated, and the label spread as proof of fakery. A forensic expert found no sign of generation \citep{404media2023}. In March 2026 an outlet run by Iran's Revolutionary Guards dismissed a genuine video of Benjamin Netanyahu, the chatbot Grok at times called it a deepfake, and a detector's result circulated in support. Verifiers confirmed the video from the caf\'e's own posts and a dated receipt \citep{euronews2026netanyahu,citizenlab2026netanyahu}. In both cases, a tool used to check authenticity became a source of the false claim.

In \nw{\RefDPublic} incidents, both in Brazil, the claim came from ordinary users. An official video of former president Jair Bolsonaro's damaged ankle monitor and an image of a Supreme Court justice leaving an aircraft were called AI-made on social media, and fact-checkers traced both to authentic recordings \citep{aosfatos2025monitor,comprova2026moraes}. No source ties these users to an interested party, so the cases fit neither the liar's dividend nor the automated verdict. They may be an expression of the generalized skepticism described in Section~\ref{sec:liar}. A single fact-check documents each case.

\subsection{Scale: high volume, limited reach}\label{sec:scale}
Most influence operations whose audience was measured used generative AI to produce content but achieved limited reach. None of the five operations that OpenAI disrupted in May 2024 scored above 2 on the Breakout Scale \citep{openai2024io}, and a separate operation, which OpenAI and Microsoft attribute to Iran, sat at the low end of that category \citep{openai2024storm}. One exception was \emph{House of News}, a fictitious channel whose synthetic presenters defended conditions in Venezuela. State television showed its videos, and two of them drew about 270,000 and more than 100,000 views on YouTube, although the most viewed dealt largely with holiday packages \citep{vice2023venezuela}. Volume was associated with harm where it fell on targeted victims, as in the sexual-deepfake chat rooms in South Korea, or on institutions that must check each item, as in court filings with invented authorities.

In answer to RQ2, the harm that sources quantify concentrates in three settings, namely targeted impersonation, professional confabulation and intimate-image abuse. The first produced transferred funds, the second sanctions and costs, and the third identified victims.

\subsection{Controls acted mostly after exposure}\label{sec:controls}
\begin{figure}[t]
\includegraphics{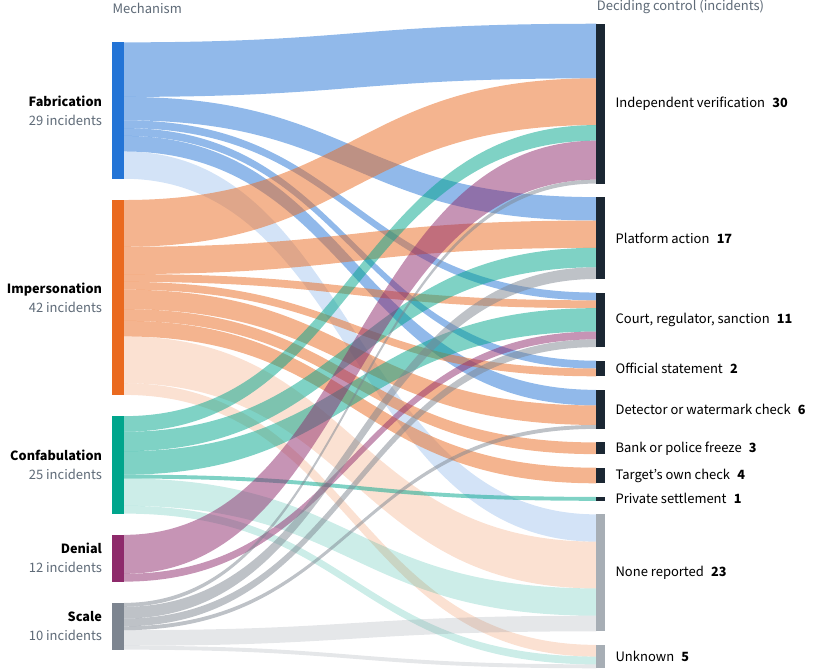}
\caption{From mechanism to deciding control. Band width scales with the number of incidents in which a mechanism and a control occur together. Incidents with several of either contribute to several bands. Pale bands end in no reported or no known control. Controls act after exposure in almost every case because attacks stopped earlier cannot enter the corpus. Exact counts are in Appendix~\ref{app:controls}.}\label{fig:controls}
\end{figure}

Figure~\ref{fig:controls} links each mechanism to the controls that decided its incidents. In answer to RQ3, independent verification was the control recorded most often (\CtrlHumanVerif{} incidents), followed by platform action (\CtrlPlatform{}) and by courts, regulators and professional sanctions (\CtrlLegalAny{}). In \CtrlNoneOrUnknown{} incidents, about 30\%, the sources report no control or leave it unknown. Fact-checkers also supply much of our evidence, so their count partly reflects how incidents entered the corpus and does not measure effectiveness.

Public denials were common but seldom reported as decisive. In \NPublicDenial{} incidents, the person or organization concerned, or an official body, publicly rejected or corrected the false content. The sources report an effect in only \nw{\CtrlOfficialAny}: an expert credited President Zelensky's swift rebuttal, along with advance warnings, with limiting the effect of the surrender video, and the tribunal in Buenos Aires cited Macri's denial among its grounds for ordering removal \citep{euronews2022zelensky,tecaba2025macri}.

Detection tools, among which we count watermark checks, played a limited role. They were recorded as a deciding control in \nw{\CtrlDetector} incidents: a recording of a Taiwanese presidential candidate that investigators judged very likely fake, imagery of Maduro's capture, imagery of the 2026 Iran war, and synthetic citizens in Bangladesh, the Philippines and Peru \citep{dailystar2026voters,verafiles2025students,convoca2026puno}. All but the first rested on a watermark left by the generator, and all were debunked after public exposure. In other incidents, such as the recordings from Tamil Nadu and the video of the Nigerian senator, experts or fact-checkers used detectors as one input among several. We record these as independent verification. In the \nw{\NImpFin} impersonations aimed at money or at access to a company, no source reports that a detector caught the attack. The sources rarely indicate whether a detector was in use, so this observation concerns the record and not detector performance. In \nw{\NImpFinBank} of these cases, banks or police froze funds; in \nw{\NImpFinTarget}, the target recognized or tested the impostor; the platform removed one scam ad; and for \nw{\NImpFinNone} the sources report no control or leave it unknown.

\section{Impersonation as an attack chain}\label{sec:threat}
Security frameworks such as MITRE ATT\&CK already list impersonation as a technique and link it to business email compromise \citep{mitre2026impersonation}. We add where synthetic media enters an attack and where controls act. To do so, we model targeted impersonation as a chain of six stages and place each documented case at the furthest stage that the sources show it reached (Figure~\ref{fig:chain}; sources in Appendix~\ref{app:chain}). These cases, twelve in all, are not the same set as the \nw{\NImpFin} impersonations aimed at money or access in Section~\ref{sec:controls}: they include the impersonations of a US secretary of state and a former Ukrainian minister, whose apparent aim was information, and exclude two mass-distributed advertising scams.

\begin{figure}[t]
\includegraphics{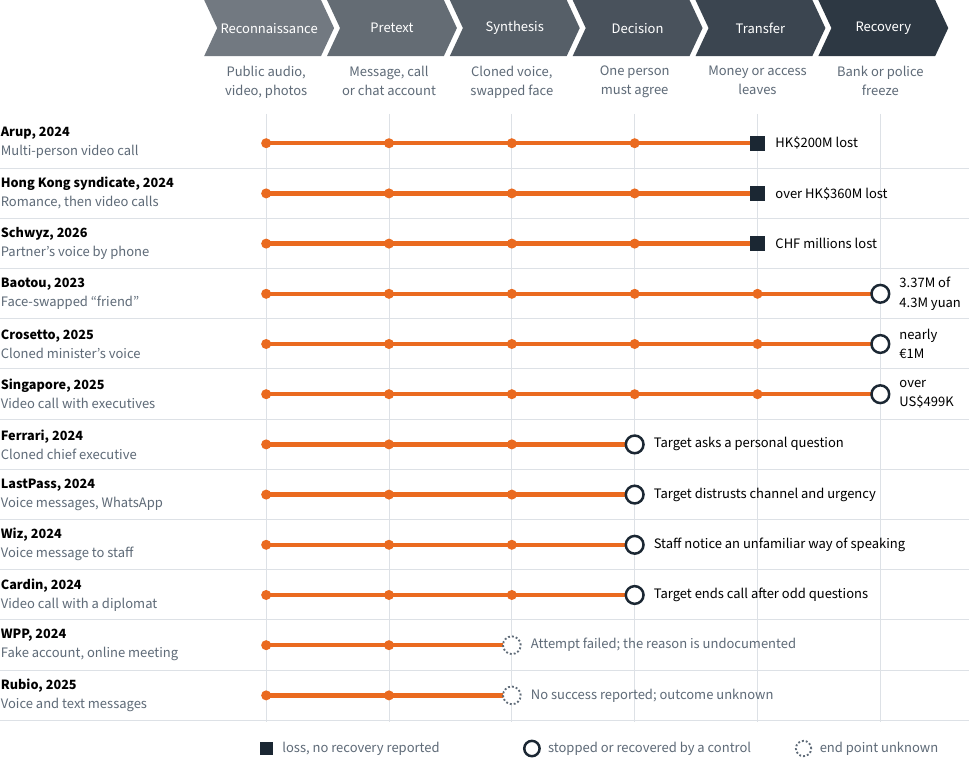}
\caption{Twelve targeted impersonations placed on a six-stage attack chain. Each line runs to the last stage that sources document. We infer the earliest stage from the use of public likenesses. Amounts are as reported.}\label{fig:chain}
\end{figure}

Three observations follow. First, every case used an ordinary channel (a message, a call or a chat account), as business email compromise does. The synthetic media made one step more convincing but did not replace the others. The pretexts are also familiar from phishing. In a laboratory study, most participants who played the phisher posed as someone the target knew and invoked time pressure or deadlines, and work-related wording predicted greater vulnerability among recipients \citep{xu2023phishing}. Second, the sources do not document live interaction in every case: they record it for the Hong Kong syndicate but do not establish it for Arup. The call to Senator Cardin appeared live to those present and matched their memory of earlier meetings. Third, where the sources give a reason for the outcome, it lies at or after the decision stage. At Arup, a call with several familiar faces overcame an employee's initial suspicion. In \nw{\NTargetStop} cases the target noticed something that did not fit: an unusual channel, a voice unlike the everyday one, questions out of character, or a personal question left unanswered. In \nw{\NImpFinBank} others, banks or police froze funds that had already been transferred.

The signs that these targets noticed do not offer dependable protection. Recognition by ear or manner relied on knowing the person well, and the personal question, which worked once, offers little protection against an attacker who has studied the target's public life. Stronger options include calling back on a number from a directory, requiring a second approver, authenticating meeting identities, and using liveness challenges that real-time generators handle poorly \citep{mittal2024gotcha}.

\section{Discussion}\label{sec:discussion}

\subsection{Principal findings}
Within the limits of a purposive sample, the corpus shows four mechanisms associated with different harms and different responses. For RQ1, the documented incidents, apart from those coded for scale alone, fall under these four mechanisms, which differ in what is false, and each required subtypes that our initial definitions did not separate. For RQ2, the deceived audience was the harmed party recorded most often, but the harm that sources quantify concentrates in a few settings: transferred funds in targeted impersonation, sanctions and costs in professional confabulation, and identified victims in intimate-image abuse. For most other incidents, the harm categories describe what was at stake. For RQ3, independent verification appeared most often among the recorded controls, but about 30\% of incidents had no reported or known control. Detection tools appeared rarely, and in two denial incidents a detector or chatbot contributed to the falsehood.

\subsection{Different mechanisms call for different defenses}
These findings suggest that no single defense covers all four mechanisms. Detection of synthetic content, which has attracted much of the technical effort, applies to fabrication and impersonation. It has little to offer against confabulation, where users often know that a machine generated the output and need to know whether it is true. In denial, an erroneous detection result can itself cause harm. Table~\ref{tab:defence} summarizes the measures that the record and the literature suggest for each mechanism.

\begin{table}[t]
\small
\caption{Defenses matched to mechanisms: what decided outcomes in the corpus, the gap that remains, and a measure intended to address it.}\label{tab:defence}
\renewcommand{\arraystretch}{1.15}
\begin{tabularx}{\linewidth}{@{}L{2.75cm}YYY@{}}
\toprule
\textbf{Mechanism} & \textbf{What decided outcomes} & \textbf{Remaining gap} & \textbf{Matched measure} \\
\midrule
\chip{F}\hspace{2pt}Fabrication & Fact-checks, platform removal and watermark checks; in a few cases an official denial, a tribunal or a regulator; all after exposure & Prevention before distribution; false scenes of real events & Marking at generation; bans on tools for intimate deepfakes; fast independent corroboration \\\addlinespace[2pt]
\chip{I}\hspace{2pt}Impersonation & Fact-checks, platform action and watermark checks for public content, and in a few cases an official denial, a tribunal or a regulator; the target's own check and bank or police freezes for targeted fraud & Prevention before payment; protection of strangers reached by scam ads & Call-back, second approval, payee checks, shared liability for fraud losses \\\addlinespace[2pt]
\chip{C}\hspace{2pt}Confabulation, mediated & Professional and court sanctions; in one case each, an academic's check and a pause of the writing tool & Cases continue to accumulate & Verification duties built into professional workflow and training \\\addlinespace[2pt]
\chip{C}\hspace{2pt}Confabulation, direct & Product pauses and fixes; fact-checks, expert analysis or a Community Note in some cases; one settlement & No accountable intermediary & Product-level audits of accuracy and attribution; systemic-risk duties \\\addlinespace[2pt]
\chip{D}\hspace{2pt}Denial & Fact-checks, expert analysis and provenance evidence such as metadata and matching images; court rulings & Automated verdicts carry unearned authority & Provenance at capture; calibrated detector reports; sourced vindication \\
\bottomrule
\end{tabularx}
\end{table}

Provenance plays a complementary role. It can counter denial when cameras sign authentic content at capture, and fabrication when generators mark their output. Context analysis appears best suited to scale and denial. In the denial incidents, matching photographs, metadata and a dated receipt vindicated authentic content. Automated tools supported some of these assessments, but none settled a denial alone. This division of labor accords with interviews with 29 professional fact-checkers, who position language models as assistive tools in human-led workflows and report hallucinations and difficulty in tracing sources \citep{bozkurt2026factcheckers}.

\subsection{Procedure and detection: a hypothesis}\label{sec:hypothesis}
In the targeted impersonation frauds we document, the only controls recorded were the target's own recognition or question and the freezing of payments, and no source reports that a detector caught the attack. None of these was a formal procedure such as a call-back or a second approval, which police and cybersecurity authorities recommend \citep{spf2025deepfake,bacs2026ceo}. Together, the pattern and this advice motivate the hypothesis that \emph{verification and payment procedures influence the outcome of targeted impersonation more than detection does}. Testing it requires a controlled comparison, for two reasons. Attacks stopped by a check, whether human or automated, produce no loss and rarely come to light, and the sources do not indicate whether a detector was in place in the successful frauds. The first study in our research agenda would provide this comparison for verification procedures (Section~\ref{sec:directions}).

\subsection{Reconciling documented harm with modest effects}
Our findings agree with the skeptical view at the level it addresses. Most influence operations whose audience was measured gained little reach, and no source we read attributes an election result to generative AI \citep{dfrlab2024sa,aspi2024taiwan,dismislab2024review,denadal2024}. Electoral effects are in any case difficult to identify, because exposure goes unobserved, audiences select themselves and no counterfactual electorate exists. The democratic harms recorded in the corpus lie elsewhere: in false instructions to voters, in how parties campaign, and in attempts to discredit authentic evidence.

Much of the harm that sources document arose in settings where public attention plays no part, such as a video call, a court filing or a school messaging group. Limited demand for misinformation does not protect these victims. The skeptical account and ours therefore apply at different levels, and each yields a testable prediction. Ours implies that, in representative complaint data, losses arise mainly from targeted contact rather than from mass-distributed content. The skeptical view implies that platform data will show no measurable change in belief or votes caused by generative content.

Such comparisons require care, because the indicators reported here capture different constructs. View counts come from platforms and measure exposure, not belief. Categories such as epistemic (\HarmEpistemic{} incidents) or democratic harm (\HarmDemocratic{}) state what was at stake. Money transferred and sanctions imposed, by contrast, are measured effects.

\subsection{Actors and politics}
Where the sources place the producer of synthetic political content in a country, they name the target's own country, with one exception. In \PolActUnknown{} of \DomPoliticsElections{} political incidents they identify no producer. The domestic producers are a party official, a campaign chief, a candidate's supporters, a political consultant and the White House. The exception, the video of a coup in France, came from a young creator in Burkina Faso who reportedly wanted attention and income, not influence \citep{heise2025coup}. Foreign operations that touched on elections, such as the one attributed to Iran, are counted under influence operations and not here. Campaigns and politicians otherwise appear as \emph{deniers} of authentic material, and governments are not only victims: two denials and one altered photograph came from presidents or their offices.

Across the corpus as a whole, the sources seldom establish a cross-border origin. Of the \NHumanActor{} incidents with a human or unknown producer, only \nw{\CrossYes} are known to cross a border, and all of these except the coup video concern war or influence operations. A further \CrossUnknown{} are undetermined. Covert operations are designed to prevent attribution, and attribution itself remains contested. Reactions to foreign interference divide along partisan lines \citep{tomz2020public}. Persona campaigns in Venezuela and Burkina Faso favored governments, but neither has been attributed to one.

Our evidence is limited to narrow categories of harm and cannot justify broad restrictions on political speech. These categories are false voting instructions, unauthorized impersonation of candidates, fraud at the point of payment and intimate-image abuse. Measures that rely on it should meet the tests of legality, necessity and proportionality in Article~19(3) of the International Covenant on Civil and Political Rights. Earlier work documents the risk of overreach. Politicians have used the ``fake news'' label to delegitimize the press \citep{ps_egelhofer2019fake}, laws in at least 21 countries require or encourage platforms to remove disfavored speech by machine learning \citep{ps_freedomhouse2023}, and alarmist coverage of disinformation raises support for restrictive regulation \citep{ps_jungherr2024alarmist}. Policy against disinformation can damage the democratic goods it aims to protect \citep{tenove2020protecting}. Evidence on public attitudes points the same way. In a survey of 1,010 US social media users, labeling content and fact-checking advertisements drew more support than moderating or removing content or accounts, and perceived fairness was the factor most strongly associated with support \citep{king2026support}.

\subsection{Liability for confabulated statements}\label{sec:liability}
Confabulation reveals a gap in the allocation of responsibility. In the mediated form, an identifiable person bears responsibility, and in our corpus sanctions and costs fell on professionals under existing duties of candor and competence. In the direct form, no professional stands between the system and the reader. The closest precedent we found, \emph{Moffatt}, remains a boundary case in our corpus because no source establishes that the chatbot was generative. A Canadian tribunal held the airline to its chatbot's statement as negligent misrepresentation, in a decision that binds no other body \citep{sookman2024moffatt,manatt2024moffatt}.

No court in the cases we reviewed has held a model developer liable in defamation. In \emph{Walters v.\ OpenAI} a Georgia court found no defamatory meaning, no fault and no recoverable damages \citep{volokh2025walters,loeb2025walters}. A suit by Robby Starbuck against Meta settled \citep{volokh2025starbuck}. Two suits against Google remain open. One, brought by a Minnesota company over search overviews, was returned to state court in January 2026 \citep{volokh2025wolfriver,volokh2026wolfriver}; the other, by Starbuck, survived a motion to dismiss in July 2026 \citep{starbuck2026google,aljazeera2025starbuck}. Section~230 of the US Communications Decency Act protects providers only for information supplied by \emph{another} party \citep{us230}, and scholars debate whether a model's output qualifies \citep{volokh2023libel,henderson2023liability}. The decision in \emph{Starbuck v.\ Google} did not mention it. In the decisions reviewed so far, the contested issue has been fault rather than immunity. Where fault must be proven, access to evidence becomes decisive, and disputes over AI systems are often settled or dismissed because the relevant facts lie in proprietary models, logs and databases \citep{cen2026barriers}.

Allocating the duty of care requires a choice among developer, deployer and adopting professional. Placing it on the professional appears practicable, and the English court went further, asking leaders of the profession to take ``practical and effective measures'' \citep[para.~9]{ayinde2025}. That still leaves victims of direct confabulation without an intermediary to hold to account. Placing it on developers would close the gap, but raises the question the open suits must answer: whether a model can publish with the fault that the tort requires.

\subsection{Current law covers the mechanisms unevenly}\label{sec:law}
Table~\ref{tab:law} sets the main legal instruments against the taxonomy. Fabrication receives the best coverage, above all in the case of intimate deepfakes, where the EU now regulates the tool as well as the content. Since December 2, 2026, it prohibits AI systems that generate realistic intimate depictions of identifiable people without explicit consent, or child sexual abuse material \citep{eu2026omnibus}. Transparency duties reach both fabrication and impersonation but presuppose a cooperative producer. They bind legitimate actors but are unlikely to reach criminal ones. Direct confabulation falls mainly under systemic-risk duties on very large platforms and general-purpose models \citep{pl_eu2022dsa,eu2024aiact}. The revised Product Liability Directive does not compensate reputational harm \citep{eu2024pld}.

Denial receives the least. No content regulation that we examined addresses it, and in litigation it falls to the law of evidence. In that field, the US advisory committee concluded in May 2026 that a rule on deepfakes was not yet warranted, because few courts had faced the problem \citep{uscourts2026fre707}.

\paragraph{Costs of regulation} Three trade-offs recur. First, labels can reduce trust in true content. Headlines marked as AI-generated were rated less accurate whether they were true or false \citep{pl_altay2024labels}, and warnings on some false items made unmarked ones more credible \citep{pl_pennycook2020implied}. Second, short deadlines may favor removal over review. The US TAKE IT DOWN Act requires removal within 48 hours and provides no counter-notice \citep{us2025takeitdown}, which critics say invites abuse \citep{eff2025takeitdown}. India's 2026 rules allow as little as two or three hours \citep{pl_pib2026sgi}. The EU Digital Services Act offers a counterweight in statements of reasons, internal appeals and penalties for abusive notices \citep{pl_eu2022dsa}. Third, vaguely defined offenses can invite abuse. China's rules bar synthetic ``false news'' \citep{cac2022deepsynthesis}, whereas the UN Special Rapporteur holds that prohibiting false information does not in itself constitute a legitimate aim and that vague false-news laws have been used against journalists and opponents \citep{pl_un2021disinfo}.

\paragraph{Procedural controls in law} Procedural controls on payments can be required by law. Euro-area payment providers must now check the payee's name before a transfer \citep{pl_eu2024instant}, which catches misdirected payments but not a transfer to an account the victim was told to use. UK firms must reimburse many victims of authorized payment fraud up to \pounds{}85{,}000 \citep{pl_psr2024app}, which gives banks a reason to add friction at the moment of decision. Neither rule targets corporate treasuries of the Arup kind, and no instrument in Table~\ref{tab:law} requires call-back or second approval.

\begin{table}[p]
\footnotesize\setlength{\tabcolsep}{4pt}
\caption{Legal instruments set against the taxonomy, as of December 17, 2026. Letters show the mechanisms that each instrument reaches. Based on primary texts unless marked as a secondary source.}\label{tab:law}
\begin{tabularx}{\linewidth}{@{}L{3.2cm}L{3.5cm}L{2.7cm}YL{1.6cm}@{}}
\toprule
\textbf{Instrument} & \textbf{Status and dates} & \textbf{Duty-holder} & \textbf{Duty and sanction} & \textbf{Reaches} \\\addlinespace[2pt]
\midrule
EU AI Act, Reg.\ (EU) 2024/1689, Art.~50(2) \citep{eu2024aiact} & Applies from Aug 2, 2026; systems on the market before then had until Dec 2, 2026 (Art.~111(4), added by Reg.\ (EU) 2026/1744) \citep{eu2026omnibus} & Providers of generative systems & Machine-readable, detectable marking of outputs, as far as technically feasible; Member-State fines up to \texteuro{}15M or 3\% of turnover (Art.~99(4)(g); lower of the two for SMEs) & \chip{F}\chip{I} if provider cooperates \\\addlinespace[2pt]
EU AI Act, Art.~50(4) & Applies from Aug 2, 2026, no transition & Deployers (excl.\ personal non-professional use, Art.~3(4)) & Disclose deepfakes; limited duty for evidently artistic, satirical or fictional works; disclose AI text on matters of public interest unless human-reviewed under editorial responsibility & \chip{F}\chip{I} \\\addlinespace[2pt]
EU AI Act, Art.~5(1)(ba)--(bb), inserted by Reg.\ (EU) 2026/1744 \citep{eu2026omnibus} & Applies from Dec 2, 2026 & Providers (intended or foreseeable use); deployers & Ban on systems generating realistic intimate depictions of identifiable persons without explicit consent, and CSAM; up to \texteuro{}35M or 7\% & \chip{F} intimate \\\addlinespace[2pt]
EU AI Act, Arts.~53, 55 \citep{eu2024aiact}; DSA Arts.~34--35 \citep{pl_eu2022dsa} & Chapter V applies from Aug 2, 2025; DSA in force & GPAI providers (systemic risk); very large platforms and search engines & Model evaluation; systemic-risk assessment and mitigation (DSA: incl.\ electoral processes) & \chip{C}\chip{S} direct form \\\addlinespace[2pt]
US TAKE IT DOWN Act, Pub.\ L.\ 119-12 \citep{us2025takeitdown} & Enacted May 19, 2025; platform duties apply since May 19, 2026 & Publishers; covered platforms & Crime to knowingly publish intimate images incl.\ ``digital forgeries'' (up to 2 years for adult victims, 3 for minors); removal within 48 hours of a valid request, enforced by the FTC & \chip{F} intimate \\\addlinespace[2pt]
China, Deep Synthesis Provisions \citep{cac2022deepsynthesis} & In force Jan 10, 2023 & Service providers; users & Label synthetic content; prompt users to obtain separate consent of a person whose face or voice is edited (Art.~14); no false news information or damage to the national image (Art.~6) & \chip{F}\chip{I} and speech \\\addlinespace[2pt]
China, Labeling Measures and national standard \citep{cac2025labelling} & In force Sep 1, 2025 & Generation and distribution services & Explicit and implicit (metadata) labels; mandatory national standard & \chip{F}\chip{I} \\\addlinespace[2pt]
EU Product Liability Directive (EU) 2024/2853 \citep{eu2024pld} & Products placed on the market after Dec 9, 2026 (Art.~2(1)) & Manufacturers incl.\ software; open source outside commerce excluded & Strict liability for death, injury incl.\ medically recognized psychological harm, property damage, data loss & No reputational harm \\\addlinespace[2pt]
EU AI Liability Directive (proposal) \citep{ep2025aild} & Withdrawn, OJ notice of Oct 6, 2025 (secondary source) & -- & -- & -- \\\addlinespace[2pt]
US proposed Fed.\ R.\ Evid.\ 707 \citep{uscourts2026fre707} & Published for comment Aug 2025; May 2026: no action recommended, held for study & Courts, proponents & Reliability standard for machine output offered without an expert & \chip{C} as evidence \\\addlinespace[2pt]
US Fed.\ R.\ Evid.\ 901, deepfake amendment \citep{uscourts2026fre707} & Considered; May 2026: ``not warranted'' for now, draft held in abeyance & Courts & Authentication of alleged deepfakes & \chip{D} \\\addlinespace[2pt]
\bottomrule
\end{tabularx}
\end{table}

\subsection{The role of media literacy}
Media literacy can complement these controls but will probably not replace them. Prebunking works at scale \citep{roozenbeek2022inoculation} but fades within two months without reinforcement \citep{pl_maertens2021longterm}, and some inoculation games made people distrust all news instead of judging it better \citep{pl_modirrousta2023gamified}. Lessons in lateral reading improved students' evaluation of sources \citep{pl_wineburg2022lateral}. An hour of training in India did not improve identification on average, and some partisans did worse \citep{ss_badrinathan2021educative}.

The taxonomy suggests organizing instruction by mechanism. For fabrication, it should teach the search for independent corroboration, and for impersonation, a procedure such as calling back rather than the inspection of faces and voices. For confabulation, it should explain how models produce fluent errors \citep{pl_unesco2024students} and make verification a professional duty. For denial, it should convey that a detector's verdict remains a claim to be checked.

\subsection{Beyond North America and Europe}
The \NOutsideWest{} incidents outside North America and Europe range from Sudan and Myanmar to high-income settings such as Israel, Taiwan and South Korea. They were sought deliberately and without a sampling frame, so we make no comparison of rates. Within this corpus, however, at least one tactic appears there first. The candidate who ``withdraws'' just before a vote surfaced in Bangladesh in January 2024, and in Buenos Aires and Ireland in 2025. Endorsements by dead leaders are absent from the North American and European cases in this corpus. Some incidents in these regions spread through messaging apps, including WhatsApp in Burkina Faso and Telegram in South Korea \citep{vice2023burkina,cbs2024korea}. Rules on synthetic campaign speech were often missing. Indonesia's election commission had none on AI \citep{benarnews2024suharto}. In one case, existing law allowed a fast response: the Buenos Aires tribunal gave X two hours to remove the posts \citep{tecaba2025macri}. Industry commitments, such as the 2024 accord on deceptive election content \citep{ps_techaccord2024}, cannot be linked to any deciding control in our data. Regional fact-checkers and newsrooms supplied evidence for many of these incidents. Sustaining them may matter at least as much as importing labeling duties, which bind only cooperative providers.

\section{A research agenda}\label{sec:directions}
The analysis by mechanism suggests nine research directions (Table~\ref{tab:rd}), of which we regard three as priorities.

\paragraph{Verification procedures under attack} Which procedure most reduces compliance with fraudulent requests, at what cost to genuine ones, and does the answer change with real-time synthesis? We propose a preregistered field experiment in consenting organizations that compares six conditions (no protocol, automated detection alert, call-back, liveness challenge, second approval, and call-back combined with a detection alert), crossed with attacker capability. The outcomes are compliance with a sandboxed payment instruction, delay, and rejection of legitimate requests. The experiment would require ethics approval for deception, consent from every person whose likeness is synthesized, no live payment systems, and a guarantee that individual results never reach the employer \citep{finn2007phishing}. Because it includes both procedural and detection conditions, this design would test the part of the hypothesis of Section~\ref{sec:hypothesis} that concerns verification. Payment delays and freezes would require a separate study with banks.

\paragraph{Detector error on authentic media} Benchmarks usually test how well detectors flag synthetic content, and less often how they perform on authentic content from difficult settings. How often do they classify authentic media from wars, crises and campaigns as synthetic, and can a denier induce that error by re-encoding, cropping or screen capture? A benchmark of verified authentic material, evaluated for calibration as well as accuracy, would show under what conditions a verdict deserves weight. Survey experiments on the model of \citet{schiff2025liar} could compare ways of reporting it.

\paragraph{Confabulation in deployed products} Hallucination benchmarks test models, while direct confabulation in our corpus reached users through products, some of which place false statements under a publisher's name. A longitudinal audit with publishers could separate failures of retrieval from failures of generation, and randomized design experiments could test whether abstention and source attribution reduce both errors and their uptake.

\begin{table}[t]
\small
\caption{Nine research directions matched to mechanisms. The first three have priority. Asterisks mark studies with human participants, which require ethics approval and informed consent.}\label{tab:rd}
\renewcommand{\arraystretch}{1.12}
\begin{tabularx}{\linewidth}{@{}rL{1.55cm}YL{6.1cm}@{}}
\toprule
& \textbf{Targets} & \textbf{Question} & \textbf{Design} \\
\midrule
1 & \chip{I} & Which verification procedures defeat interactive impersonation, and at what cost? & Field experiment in consenting organizations* \\
2 & \chip{D}\chip{F} & How often do detectors classify authentic media as synthetic, and can that error be induced? & Calibration audit on verified media; survey experiments* \\
3 & \chip{C} & How often do deployed products misstate sources, and which designs prevent it? & Longitudinal audit; randomized design experiments* \\
\addlinespace[3pt]
4 & \chip{C}\chip{D} & How reliable are chatbots as verifiers of war footage, across languages? & Repeated-prompt audit against fact-checked clips \\
5 & \chip{I}\chip{C}\chip{D} & Does mechanism-specific prebunking outperform training to spot artifacts? & Preregistered trials with delayed follow-up* \\
6 & \chip{I} & When do election impersonations strike, and which consent rules do voters accept? & Fact-checkers' tipline data; conjoint surveys* \\
7 & \chip{F}\chip{D} & Do debunked false scenes lower belief in authentic footage of the same event? & Survey experiment; trace analysis* \\
8 & \chip{F} & Do bans on tools reduce intimate-image abuse, or displace it? & Compliance audit; participatory work with schools* \\
9 & \chip{C}\chip{S} & Can mechanism and outcome be coded reliably at scale, and is input poisoning distinct from missing data? & Extension of existing incident databases; matched chatbot audits \\
\bottomrule
\end{tabularx}
\end{table}

\section{Scope and limitations}\label{sec:limitations}
\paragraph{Selection} The corpus consists of a purposive sample of incidents that drew the attention of journalists, fact-checkers or courts. That attention follows news values \citep{ss_harcup2017news} and the location and priorities of verification organizations \citep{ss_graves2018boundaries}, not incidence. Attacks intercepted before exposure and most harm to private individuals therefore fall outside its scope. English-language sources predominate, and because the second search targeted gaps in the first, the composition of the corpus partly reflects the sampling strategy. The counts characterize the documented record and should not be read as estimates of prevalence or trend. The corpus covers only incidents involving AI. It documents the harm associated with them and does not estimate the share attributable to AI as opposed to conventional means.

\paragraph{Coding} We refined the taxonomy on the incidents it describes and subsequently applied it to the \NSecond{} cases of the second search. The boundaries between fabrication and impersonation, and between confabulation and denial, follow written rules, and Appendix~\ref{app:sens} reports the counts obtained under alternative rules.

\paragraph{Evidence} We mark incidents for which we could not access a primary document and retain the sources' qualifications about the role of AI (Section~\ref{sec:contested}). Reach figures come from platforms and have not been independently audited. Reported losses comprise both single events and aggregates, without adjustment to a common year. The record runs to December 17, 2026, for the first search and December 22, 2026, for the second. The status of pending litigation may since have changed.

\section{Conclusion}\label{sec:conclusion}
The documented record does not support treating generative-AI misinformation as a single problem. Generative AI can falsify scenes, speakers and statements, and its existence lends plausibility to the claim that authentic evidence is false. Across \NInc{} documented incidents, these mechanisms were associated with different harms and different responses. The highest reported view counts belonged to fabrications, many of which were rebutted or removed. Realized financial losses to victims arose only from impersonation. Professional sanctions followed confabulation, and fell on those who relied on the output rather than on those who built the system. In two denial incidents, a detector or chatbot contributed to the discrediting of authentic evidence.

We release the corpus, the codebook and the analysis code to enable replication and extension of this work, and the field experiment we propose can examine the relative influence of procedure and detection. For research and policy, the findings imply that asking whether content is synthetic does not suffice. It matters equally which link in the chain of evidence has failed, because the answer indicates which actors can repair it.

\section*{Data protection and research ethics}\label{sec:ethics}
The study analyzes public documents and involved no human participants. The documents nonetheless concern identifiable people, some of them victims. We name only public figures and parties to reported judgments where the name identifies the incident; others are described by role. Minors are never named, nor is any school or class that would identify child victims; where the title or address of an official source names one, we omit it. We describe intimate content and never reproduce or link to it. Allegations are reported as allegations, and criminal outcomes as decided, including acquittals and pardons. The dataset contains no synthetic media, prompts or links to abusive services, and corrections or removal requests can be sent to the corresponding author.

Under Article~2.2 of the Canadian Tri-Council Policy Statement (TCPS~2, 2022), research that relies only on public information carrying no reasonable expectation of privacy does not require ethics review, and under the US Common Rule such work falls outside human-subjects research (45 CFR 46.102(e)).

\section*{Data availability}
The coded corpus, the codebook, the source notes and the analysis code are openly available in Zenodo \citep{dataset2026}, the data under a CC BY 4.0 license and the code under the MIT license. All counts, the tables derived from the corpus and the data figures in this article can be regenerated from the deposit. Sources are cited by link and remain subject to their publishers' terms.

\section*{Author contributions}
Conceptualization, supervision, writing (review and editing): the authors. Validation: R.M.G. All authors approved the submitted version.

\section*{Funding}
The authors declare that no financial support was received for this research.

\section*{Conflict of interest}
The authors declare that the research was conducted in the absence of any commercial or financial relationships that could be construed as a potential conflict of interest.

\section*{Use of generative AI}
Claude Opus 5.5 was used to search for incidents, to assign the first codes, and to draft and correct the text. The authors take full responsibility for the content of the article and the dataset.

{\small
\bibliographystyle{plainnat}
\bibliography{refs}}

\clearpage
\appendix
\section{Controls by mechanism}\label{app:controls}
\begin{table}[H]
\small
\caption{Deciding control by mechanism (F fabrication, I impersonation, C confabulation, D denial, S scale). An incident may have several controls and mechanisms, so columns can sum to more than the totals.}\label{tab:control}
\begin{tabular}{@{}>{\raggedright\arraybackslash}p{6.6cm}rrrrrr@{}}\toprule
Deciding control & F & I & C & D & S & Incidents\\\midrule
Synthetic-media detector or watermark check & 4 & 5 & 0 & 0 & 1 & 6\\
Independent verification (fact-check, expert analysis, provenance evidence) & 14 & 12 & 4 & 10 & 1 & 30\\
Platform action (moderation, label, Community Note, vendor ban) & 6 & 7 & 5 & 0 & 3 & 17\\
Court, tribunal, professional sanction, regulator, police or electoral body & 2 & 2 & 6 & 2 & 2 & 11\\
Official statement (may come from an interested party) & 2 & 2 & 0 & 0 & 0 & 2\\
Private settlement & 0 & 0 & 1 & 0 & 0 & 1\\
Bank or police freeze of funds & 0 & 3 & 0 & 0 & 0 & 3\\
Target's own check or question & 0 & 4 & 0 & 0 & 0 & 4\\
None reported & 7 & 12 & 7 & 0 & 4 & 23\\
Unknown & 0 & 3 & 2 & 0 & 1 & 5\\
\midrule Incidents per family & 29 & 42 & 25 & 12 & 10 & 92\\
\bottomrule\end{tabular}

\end{table}

\section{Sensitivity to coding and inclusion choices}\label{app:sens}
\begin{table}[H]
\small
\caption{Counts under alternative choices. Out.: outside North America and Europe. Pol.: political incidents. Pol.\,I: political incidents with impersonation. Dem.: incidents coded for democratic harm. The row for mechanisms as first recorded includes the confabulation code added to W2 (Table~\ref{tab:recode}); without it, that count is 24. The row for probable AI origin covers images only.}\label{tab:sens}
\begin{tabular}{@{}>{\raggedright\arraybackslash}p{5.4cm}rrrrrrrrrr@{}}\toprule
Coding variant & $n$ & F & I & C & D & S & Out. & Pol. & Pol.\,I & Dem.\\\midrule
Main coding & 92 & 29 & 42 & 25 & 12 & 10 & 40 & 29 & 19 & 36\\
Mechanisms as first recorded & 92 & 32 & 38 & 25 & 12 & 10 & 40 & 29 & 19 & 36\\
Fully checked incidents only & 79 & 24 & 34 & 24 & 9 & 9 & 31 & 22 & 14 & 30\\
Aggregates removed & 86 & 28 & 40 & 23 & 12 & 6 & 38 & 29 & 19 & 35\\
Harm does not require belief removed & 85 & 24 & 41 & 24 & 12 & 8 & 38 & 28 & 18 & 35\\
Fraud and intimate-image abuse removed & 75 & 24 & 30 & 25 & 12 & 8 & 34 & 29 & 19 & 36\\
Openly synthetic or audience-aware campaign speech removed & 89 & 28 & 39 & 25 & 12 & 10 & 38 & 26 & 16 & 33\\
Incidents with only probable AI origin removed (B3, N19) & 90 & 27 & 42 & 25 & 12 & 10 & 40 & 28 & 19 & 36\\
First search only (second, targeted search removed) & 68 & 22 & 28 & 22 & 7 & 9 & 27 & 15 & 11 & 26\\
Boundary cases added back & 99 & 31 & 47 & 26 & 12 & 11 & 45 & 34 & 23 & 41\\
\bottomrule\end{tabular}

\end{table}

\begin{table}[H]
\small
\caption{Harm by mechanism. Each cell gives the number of incidents and, in parentheses, the number in which a source states the harm; in the others we inferred it. An incident may have several mechanisms and harms. The table omits four failed attacks with no realized harm, one loss alleged only in litigation and the two incidents coded for scale alone.}\label{tab:harm}
\begin{tabular}{@{}lrrrr@{}}\toprule
Harm & Fabrication & Impersonation & Confabulation & Denial\\\midrule
Financial & 1 (1) & 7 (7) & 5 (5) & 0\\
Legal & 3 (3) & 2 (2) & 10 (5) & 2 (0)\\
Reputational & 16 (9) & 13 (6) & 15 (8) & 2 (0)\\
Democratic & 16 (3) & 27 (7) & 2 (1) & 4 (0)\\
Safety & 11 (6) & 3 (1) & 1 (0) & 1 (0)\\
Epistemic & 17 (3) & 18 (3) & 12 (5) & 12 (0)\\
\bottomrule\end{tabular}

\end{table}

\section{Evidence for the attack chain}\label{app:chain}
\begin{table}[H]
\footnotesize
\caption{Targeted impersonations aimed at money, access or information. n.r.: not reported in the sources read.}\label{tab:chain}
\begin{tabularx}{\linewidth}{@{}L{1.7cm}>{\raggedright\arraybackslash}XL{2.8cm}L{2.7cm}L{2.9cm}@{}}
\toprule
\textbf{Incident} & \textbf{Pretext and channel} & \textbf{Synthesis} & \textbf{Decision and transfer} & \textbf{Outcome and control} \\
\midrule\addlinespace[2pt]
Arup & Message from the ``CFO'' about a confidential transaction; employee initially suspicious; multi-person video call \citep{cfodive2024arup,fortune2024arup} & Video and voice of CFO and colleagues; whether participants interacted live is not established & 15 transfers to five Hong Kong accounts & HK\$200M lost; discovered by checking with head office; recovery n.r. \\
HK syndicate & Online romance, then video calls; fake crypto platforms \citep{decrypt2024hk,therecord2024hk} & Live face and voice swaps to appear as non-existent women (persona) & Deposits to fake platforms, many victims & over HK\$360M aggregate; 27 arrests; recovery n.r. \\
Schwyz & Phone calls from a known partner about a confidential deal \citep{srf2026schwyz} & AI-altered voice & Several transfers to an account in Asia & Several million francs lost; recovery n.r. \\
Baotou & WeChat video call from a ``friend'' \citep{chinadaily2023baotou} & Face swap & Transfer of 4.3M yuan from a company account & 3.37M yuan halted by police and bank \\
Crosetto & Phone calls; ransom for ``kidnapped journalists'' \citep{euronews2025crosetto} & Cloned voice of a minister & Two transfers, reported as nearly \texteuro{}1M & Funds frozen by police \\
Singapore & WhatsApp message from the ``CFO''; supposed lawyer; non-disclosure agreement; Zoom call \citep{spf2025deepfake} & Video of the CEO and others & One transfer of over US\$499{,}000 & Victim alerted the bank at a second request; full amount withheld or seized \\
Ferrari & WhatsApp messages and a call about a confidential deal \citep{fortune2024ferrari} & Cloned voice and accent & Executive noticed intonation; asked about a book & Caller hung up (single original report) \\
LastPass & Calls, texts and a voicemail on WhatsApp \citep{bleeping2024lastpass} & Cloned voice of the CEO & Employee did not respond & Unusual channel and urgency raised suspicion \\
Wiz & Voice message to dozens of employees \citep{techcrunch2024wiz} & Voice cloned from a conference talk & Credentials requested; none reported lost & Employees knew his everyday voice \\
Cardin & Email, then a video call with a ``former minister'' \citep{nbc2024cardin,ap2024cardin} & Video and voice, apparently live & Political statements sought & The senator and staff ended the call; State Department confirmed the deception \\
WPP & Fake WhatsApp account using a public photo; Teams meeting \citep{techradar2024wpp} & Voice clone of another executive and YouTube footage; fake CEO only in chat & n.r. & Unsuccessful; why is undocumented \\
Rubio & Signal account in the secretary's name; officials abroad and at home \citep{cbs2025rubio,pbs2025rubio} & AI voice and text messages & Access to information or accounts (cable's assessment) & Outcome unknown \\
\bottomrule
\end{tabularx}
\end{table}

\section{Excluded leads and changes to the coding}\label{app:changes}
\paragraph{Leads that failed the evidence criterion} (i)~A ``kidnapping'' call in Arizona in 2023, in which cloning is the victim's inference \citep{azfamily2023destefano}. (ii)~Harmful advice from the ``Tessa'' chatbot of a US eating-disorder charity, whose generative nature is disputed \citep{nbc2023neda}. (iii)~Synthetic bylines at \emph{Sports Illustrated}, where AI generation of the articles is not established. (iv)~Romania's annulled 2024 presidential vote, for which the sources describe coordinated accounts but no generative AI \citep{portsmouth2024romania}. (v)~A ``former student'' video about Tim Walz, which Microsoft attributes to a Russian operation \citep{microsoft2024walz} but for which the use of AI is not established. (vi)~An audio attributed to the Nigerian candidate Peter Obi, whose authenticity is established neither way \citep{icir2023obi}. (vii)~Widely shared ``F-35'' clips from the 2025 Israel--Iran war, which came from a video game \citep{aap2025arma}; genuinely synthetic clips from the same war are counted \citep{aap2025veo}. (viii)~Claims that Donald Trump's address after the killing of Charlie Kirk was AI-made: experts found no sign of generation, but the video had visible edits, so its status as an unaltered original is unsettled \citep{ebu2025kirk}.

\begin{table}[H]
\small
\caption{Changes made after the first coding. Labels refer to Appendix~\ref{app:incidents}.}\label{tab:recode}
\begin{tabularx}{\linewidth}{@{}L{3.6cm}L{5.2cm}Y@{}}
\toprule
\textbf{Incidents} & \textbf{Change} & \textbf{Reason} \\
\midrule
A01--A03, R14 & Fabrication to impersonation (invented persona) & The deception concerns who is speaking \\
W2 & Confabulation added to denial & A detector's false verdict is a system's false statement \\
W3 & Reach of game footage removed & Only the synthetic part of a mixed episode is coded \\
A06, A08, A11 & No longer counted & Labeled satire; consent; contested AI origin \\
A07, A12, A16 & No longer counted & AI finding rested on the depicted person's side alone \\
R10, R12, R27; R11 & Court to no control; court to settlement & A lost or pending suit is not a control \\
B3, E1, R07, R09 & Control corrected to platform action (B3, R07, R09) and fact-check (E1) & The sources document these controls \\
N12, N13; A22 & Invented event added; invented event removed & The speech reports an event that did not happen; for A22 the sources do not settle whether it did \\
A19, A33, B3; N07 & Official statement removed as a control; added & A denial counts only when a source reports an effect \\
B2, N01, N03, R13, R17; R12 & Financial harm removed; marked as alleged & No loss is reported; the loss is claimed in litigation \\
A15, A31 & Police or electoral complaint to no control & A complaint with no documented effect is not a control \\
P4 & Setting changed to legal & Setting is where the falsehood acted \\
P4, R02, R03 & Professional sanction added & Sanction fell on the professional \\
B5 & No longer counted & Chatbot not shown to be generative \\
A14, A20 & Producer changed to unknown & Sources name an amplifier, or state no link to a state \\
R02 & Checked to partly checked & Primary decision not opened \\
R09, R24--R26, A26 & Setting changed to politics and elections & Setting is where the falsehood acted \\
N01--N24 & Added by the second search & Gaps in years, regions, languages, denial and failed attacks \\
A32 & Watermark check added as a control & Same rule as for the later cases N11 and N24 \\
N17, N18 & New denial subtype: users & Neither an interested party nor an automated verdict \\
N01--N03 & New control: target's own check, grouped with the personal question & The target recognized the attack without asking a question \\
First 16 incidents coded & Sources reopened & One of those counted (WPP) is now partly checked \\
All & Belief, harmed party, harm basis, countries, attribution, public denial and attempted fraud added & Added after review \\
\bottomrule
\end{tabularx}
\end{table}

\clearpage
\section{All documented incidents}\label{app:incidents}
{\scriptsize\setlength{\tabcolsep}{2.8pt}
\begin{longtable}{@{}p{0.6cm}>{\raggedright\arraybackslash}p{1.45cm}>{\raggedright\arraybackslash}p{3.9cm}>{\raggedright\arraybackslash}p{2.15cm}>{\raggedright\arraybackslash}p{1.8cm}>{\raggedright\arraybackslash}p{4.25cm}>{\raggedright\arraybackslash}p{1.15cm}@{}}
\caption{All 99 documented incidents by date: 92 counted and 7 boundary cases that are not counted. Evidence: full, part (partly checked) or not counted.}\label{tab:appendix}\\
\toprule \textbf{ID} & \textbf{Date} & \textbf{Incident} & \textbf{Mechanism} & \textbf{Control} & \textbf{Measured outcome} & \textbf{Evidence}\\\midrule\endfirsthead
\toprule \textbf{ID} & \textbf{Date} & \textbf{Incident} & \textbf{Mechanism} & \textbf{Control} & \textbf{Measured outcome} & \textbf{Evidence}\\\midrule\endhead
\bottomrule\endfoot
R23 & 2022-03 & U.S. v. Reffitt (first Jan. 6 trial): defense suggests video/images could be “deep fakes” & Denial: party & court & Jury convicted on all five counts (Mar 8, 2022); defendant pardoned by presidential proclamation of Jan 20, 2025 (full pardon for all Jan. 6 convictions except 14 named commutations, which do not include him) & part\\
W1 & 2022-03-16 & Zelensky “surrender” deepfake video and Ukraine 24 ticker hack & Fabrication: event; Impersonation: real person & official rebuttal, platform moderation & One version over 120,000 views on Twitter (Euronews, single source); no evidence of real-world military effect & full\\
A01 & 2023-01-23 & Burkina Faso: Synthesia avatars posing as American “pan-Africanists” support the military government & Impersonation: persona & vendor ban & No reach figures; spread on WhatsApp, Facebook, Twitter & full\\
R07 & 2023-01-25 & CNET AI-written finance explainers with errors & Confabulation: mediated & platform moderation & Corrections on 41 of 77 AI-assisted articles & full\\
A03 & 2023-02 & Venezuela: “House of News” Synthesia avatars aired on state TV & Impersonation: persona & unknown & One video about 270,000 YouTube views, another over 100,000 (VICE) & full\\
A02 & 2023-02-07 & Spamouflage “Wolf News” AI news anchors (Graphika assessment) & Impersonation: persona; Scale & none reported & Under 300 views per video (Graphika) & full\\
B4 & 2023-02-08 & Google Bard telescope error in launch ad & Confabulation: direct & none reported & About US\$100B market value lost; intraday fall up to \textasciitilde{}9\%; close reported \textasciitilde{}8\% (Al Jazeera: to \$99.05) & full\\
P3 & 2023-04 & ChatGPT falsely accuses Jonathan Turley of harassment & Confabulation: direct & none reported & None measured; no lawsuit filed (ABA Journal, Decrypt) & full\\
R24 & 2023-04 & Tamil Nadu minister Palanivel Thiaga Rajan calls leaked audio “fabricated”/machine-generated & Denial: party & fact check & Analysts commissioned via Rest of World/WITNESS (3 organizations) judged clip 2 authentic (DeepMedia 87\% confidence; Naples authentic; Reality Defender likely authentic); clip 1 unresolved (two inconclusive, Reality Defender “very likely fake”) & full\\
R15 & 2023-04-20 & Baotou AI face-swap “friend” video call fraud & Impersonation: real person & bank freeze & 4.3M yuan transferred; 3.37M halted by bank, 931,600 yuan outstanding (China Daily) & full\\
R22 & 2023-04-27 & Tesla argues Musk Autopilot videos “might be deepfakes” (Huang v. Tesla) & Denial: party & court & Judge called Tesla's position “deeply troubling”; tentative order (Apr 26, 2023), then order at hearing for a deposition of up to 3 hours limited to whether Musk made the statements & full\\
B3 & 2023-05-22 & Fake Pentagon explosion image moves S\&P 500 & Fabrication: event & platform moderation & S\&P 500 fell 0.26\% between 10:06 and 10:09 a.m. ET and was positive again by 10:11 (Fox Business); about 0.3\% to a session low (Bloomberg) & full\\
R10 & 2023-05 & Walters v. OpenAI (ChatGPT invented embezzlement claim) & Confabulation: direct & none reported & Summary judgment for OpenAI (Gwinnett Cty. Super. Ct., Cason J.) & full\\
R04 & 2023-05 & Court filings with AI-hallucinated content (Charlotin AI Hallucination Cases database) & Confabulation: mediated; Scale & court & 2,441 decisions worldwide incl. 1,629 US (database, last updated Dec 17, 2026); earlier: more than 1,300 worldwide incl. \textasciitilde{}800 US (Heise, Apr 2026); 1,058 US (UNC Law Library, start of June 2026) & full\\
S1 & 2023-05 & AI content-farm news sites (NewsGuard tracker) & Confabulation: mediated; Scale & none reported & 49 sites in 7 languages (NewsGuard, April 2023, published May 1, 2023) to 6,032 “AI Content Farm” sites in 16 languages (tracker, last updated Dec 10, 2026) & full\\
P4 & 2023-06-22 & Mata v. Avianca sanctions (six fake ChatGPT cases) & Confabulation: mediated & court, professional sanction & US\$5,000 penalty imposed jointly and severally on two lawyers and their firm; six non-existent opinions & full\\
R13 & 2023-07-06 & Martin Lewis deepfake video ad for a “Quantum AI” investment scam falsely presented as an Elon Musk project & Impersonation: real person & platform moderation & Lewis the most-used identity in scam ads reported to Action Fraud in 2024 (44\%), Musk 40\% (per MSE) & full\\
A05 & 2023-08 & Sudan: “Voice of Sudan” TikTok account posts AI-cloned “leaked” Bashir recordings & Impersonation: real person; Fabrication: event & platform moderation & Hundreds of thousands of TikTok views (BBC, via summaries) & part\\
A33 & 2023-08-16 & Taiwan: fake Ko Wen-je audio attacking Lai's US stopover, assessed by the Investigation Bureau as very likely deepfaked & Impersonation: real person; Fabrication: event & detector & Emailed to media outlets; Investigation Bureau assessed it “very highly likely” deepfaked (Aug 25, 2023, per TFC) & part\\
E1 & 2023-09-28 & Slovakia: fake audio of Simecka and journalist Todova “discussing rigging” & Fabrication: event; Impersonation: real person & fact check & Estimates of reach range from about 50,000 views (one Facebook sharer) to over 100,000 total (AFP, per VSquare); effect on the Sep 30 result disputed & full\\
R19 & 2023-09 & Almendralejo (Spain): AI nude images of schoolgirls & Fabrication: event & none reported & 20 victims (minors); 15 minors sentenced to one year probation on 20 counts of child abuse imagery and 20 against moral integrity & full\\
A06 & 2023-10 & Argentina: both runoff campaigns use generative AI, including a fake Milei video & Impersonation: real person; Fabrication: event & candidate disavowal & Milei's AI image of Massa as a communist about 3 million views (Context, single source); Massa said of the organ video `I don't agree with that use' & not counted\\
W2 & 2023-10-12 & Authentic Israel-Gaza atrocity photo labeled “AI-generated” by a free AI-image detector & Denial: automated; Confabulation: direct & expert analysis, fact check & None measured; viral denial posts & full\\
R27 & 2023-10 & Starbuck v. Google (alleges Bard/Gemini/Gemma outputs falsely attributed criminal misconduct to activist) & Confabulation: direct & none reported & Suit seeks at least US\$15M (Al Jazeera); Google's motion to dismiss denied in its entirety (Del. Super. Ct., Jul 24, 2026), allegations taken as true at the pleading stage & full\\
A07 & 2023-11-03 & Moldova: deepfakes of President Sandu (“resignation” and New Year video) & Impersonation: real person; Fabrication: event & official rebuttal & Resignation video shared about 1,400 times on Facebook (Digi24) & not counted\\
R01 & 2023-11 & Michael Cohen's Google Bard citations in supervised-release motion (U.S. v. Cohen, S.D.N.Y.) & Confabulation: mediated & court & No sanctions; Furman J. called episode “embarrassing and certainly negligent”; motion denied & full\\
R21 & 2023-11 & Lancaster County (Pennsylvania) private school: AI nude images of 60 girls & Fabrication: event & none reported & 60 victims (48 students, 59 minors); 347 images/videos; two juveniles each charged with 59 counts of sexual abuse of children and other offenses (DA release) & full\\
R25 & 2023-12-04 & Trump says Lincoln Project “Feeble” ad used AI & Denial: party & fact check & PolitiFact traced 30 of 31 clips; none of 21 Trump clips AI-generated; rated False & full\\
A08 & 2023-12-17 & Pakistan: PTI's labeled AI voice speech for jailed Imran Khan (consented) & Consented speech & none reported & More than 4.5 million viewers (Dawn) vs more than 5 million views (PTI claim via Al Jazeera); NetBlocks recorded about 7 hours of social media restrictions & not counted\\
B1 & 2024-01 & Arup deepfake CFO video conference & Impersonation: real person & none reported & HK\$200M (about US\$25.6M) in 15 transfers; no arrests or recovery publicly tied to this case as of late 2025 & full\\
P1 & 2024-01 & Taylor Swift non-consensual explicit deepfakes on X & Fabrication: event & platform moderation & One image \textasciitilde{}47M views in \textasciitilde{}17 hours (NYT; others report 45M or 27M) & full\\
P2 & 2024-01 & Baltimore County high-school principal: AI voice deepfake of racist remarks & Fabrication: event; Impersonation: real person & none reported & Principal suspended and later resigned (CBS); the former athletic director entered an Alford plea to one misdemeanor count of disturbing school operations and was sentenced to four months (April 2025) & full\\
A09 & 2024-01-06 & Indonesia: Golkar official posts deepfake of the late President Suharto urging a Golkar vote & Impersonation: real person & none reported & At least 4.5 million views (BenarNews, single source) & full\\
A10 & 2024-01-07 & Bangladesh: deepfakes show two independent women candidates withdrawing on or just before polling day & Impersonation: real person; Fabrication: event & fact check & No view counts; one target (Nigar) won, the other (Begum) lost & full\\
A11 & 2024-01-13 & Taiwan: Spamouflage posts “suspected” AI audio of Terry Gou (per Microsoft) and avatar videos & Impersonation: real person; Impersonation: persona; Scale & platform moderation & YouTube removed the audio before wide reach (Microsoft); at least 490 Spamouflage videos Jan 4–10, some with AI avatars (ASPI); impact judged minimal & not counted\\
E2 & 2024-01-21 & AI Biden voice robocall before New Hampshire primary & Impersonation: real person & regulator enforcement & FCC forfeiture order US\$6M (Sep 2024; Kramer told AP he won't pay, per CBS); Lingo Telecom settled for US\$1M; jury acquitted Kramer of 11 felony voter-suppression and 11 candidate-impersonation counts (Jun 13, 2025) & full\\
R02 & 2024-02 & Zhang v. Chen, 2024 BCSC 285 (two ChatGPT-invented cases in family-law application) & Confabulation: mediated & court, professional sanction & Special costs refused; counsel personally liable for costs of opposing counsel's extra work & part\\
A12 & 2024-02-07 & Pakistan: AI-cloned Imran Khan audio announces a PTI election boycott & Impersonation: real person & official rebuttal & No reliable view count & not counted\\
B5 & 2024-02-14 & Moffatt v. Air Canada, 2024 BCCRT 149 (chatbot invented refund policy) & Confabulation: direct & tribunal & C\$650.88 partial refund awarded plus interest and fees (Manatt) & not counted\\
A13 & 2024-03-04 & US: AI images of Trump with Black voters made by supporters & Fabrication: event; Impersonation: real person & fact check & One image over 1.3 million (BBC) or 1.4 million (LBC) views on X & full\\
A14 & 2024-03-09 & South Africa: deepfake Trump, Biden and Eminem endorsements and threats & Impersonation: real person & fact check, platform label & Trump-MK clip over 150,000 views; X “manipulated media” label; DFRLab found no evidence AI content affected results & full\\
N01 & 2024-04 & LastPass: deepfake audio of the chief executive sent to an employee on WhatsApp (failed) & Impersonation: real person & target check & No loss; the employee ignored the calls, texts and voicemail and reported them (company statement) & full\\
A15 & 2024-04-15 & India: deepfakes of Aamir Khan and Ranveer Singh endorsing Congress & Impersonation: real person & none reported & Police FIRs: Aamir Khan (Apr 17), Ranveer Singh (Apr 22) & full\\
A16 & 2024-04-20 & Philippines: AI audio of Marcos ordering military action against China & Impersonation: real person & official rebuttal, platform moderation & Original TikTok had 149,900 likes and 11,800 comments before removal (VERA Files) & not counted\\
B2 & 2024-05 & WPP CEO Mark Read impersonation via fake WhatsApp account and Teams call (failed) & Impersonation: real person & unknown & Attempt failed; no loss reported (Read: ``the attackers were not successful'') & part\\
R06 & 2024-05 & Google AI Overviews: glue on pizza, eat rocks & Confabulation: direct & platform moderation & Google: content-policy violation in fewer than 1 in 7 million unique queries with an Overview (company figure); “more than a dozen” fixes & full\\
W4 & 2024-05-30 & OpenAI reports disrupting five covert influence operations (attributions per OpenAI) & Scale & platform moderation & None scored above 2 on the Brookings Breakout Scale; none used AI exclusively & full\\
R17 & 2024-07 & Ferrari CEO Benedetto Vigna voice deepfake (failed) & Impersonation: real person & personal question & No loss; executive asked which book the CEO had recommended; caller hung up & part\\
R09 & 2024-07-21 & Grok tells users ballot deadlines passed in nine states & Confabulation: direct & platform moderation & False claim repeated >1 week; letter says it reached “millions” (not quantified) & full\\
R26 & 2024-08-11 & Trump says photo of Harris Detroit airport rally crowd was AI-generated & Denial: party & fact check & Photo authentic (iPhone metadata, corroborating Reuters/Getty/AP images; Farid found no manipulation); crowd \textasciitilde{}15,000 (MLive/campaign) & full\\
A17 & 2024-08-16 & Storm-2035, which OpenAI and Microsoft attribute to Iran, used ChatGPT for US-election content & Scale & platform moderation & Low end of Breakout Scale Category 2; most posts got few or no engagements & full\\
R20 & 2024-08 & South Korea Telegram sexual-deepfake crisis and criminalization of possession/viewing & Fabrication: event; Scale & none reported & 387 arrests in 2024 to late Sept, \textasciitilde{}80\% teenagers (Yonhap via CBS); new law: up to 3 years or about US\$22,600 fine for possessing or viewing; creation maximum raised to 7 years & part\\
R11 & 2024-08 & Starbuck v. Meta Platforms (Meta AI falsely said activist took part in the Jan. 6 riot) & Confabulation: direct & settlement & Settled; no disclosed payment; Starbuck to advise Meta on bias and hallucinations & full\\
N06 & 2024-08 & Brazil: scam advertisements with deepfakes of Gisele Bündchen and other celebrities & Impersonation: real person & none reported & Over R\$20M (about US\$3.9M) in suspicious funds; most victims lost under R\$100 (police, via Reuters) & full\\
N02 & 2024-09 & Senator Ben Cardin: video call with a synthetic double of former Ukrainian foreign minister Dmytro Kuleba (failed) & Impersonation: real person & target check & No disclosure reported; the senator and staff ended the call after out-of-character questions about missiles and the election (Senate Security notice) & full\\
N03 & 2024-10 & Wiz: voice message in the cloned voice of the chief executive sent to dozens of employees (failed) & Impersonation: real person & target check & No credentials reported lost; employees noticed that the voice, cloned from a conference talk, did not match his everyday speech (chief executive) & full\\
A18 & 2024-10-03 & Hurricane Helene: AI image of a crying girl with a puppy shared by a party official & Fabrication: scene & fact check & None measured; RNC committeewoman kept the post after learning it was AI & full\\
R14 & 2024-10-14 & Hong Kong deepfake romance-investment syndicate (“Secret Word”) & Impersonation: persona & none reported & 27 arrests; losses >HK\$360M (about US\$46M); running since about Oct 2023 & full\\
R05 & 2024-12 & Apple Intelligence notification summaries misstate BBC/NYT headlines & Confabulation: direct & platform moderation & False alerts: Mangione “shot himself” (BBC, Dec 2024); Netanyahu “arrested” (NYT); Littler won before final and Nadal “came out” (BBC, Jan 3, 2025) & full\\
A19 & 2025-01-09 & Los Angeles fires: Grok-made images of the Hollywood sign burning & Fabrication: event & fact check & None measured & full\\
R16 & 2025-02 & AI voice clone of Italian Defense Minister Crosetto used to extract “ransom” money from business leaders & Impersonation: real person & bank freeze & Reported as nearly EUR 1M paid by Massimo Moratti in two transfers (Reuters via Cyprus Mail; ANSA: about EUR 1M per judicial sources); traced to a Dutch account and frozen & full\\
A20 & 2025-03-06 & Chatbots repeat narratives of the pro-Kremlin “Pravda” network (“LLM grooming”, contested) & Confabulation: direct; Scale; Input poisoning (candidate) & unknown & NewsGuard: 10 leading chatbots repeated Pravda narratives 33\% of the time; NewsGuard and ASP: 3.6M articles in 2024; HKS audit: 5\% of 416 responses supported Kremlin disinformation, 8\% cited Pravda domains & full\\
N04 & 2025-03-25 & Singapore: finance director joins a Zoom call with deepfaked executives and transfers funds & Impersonation: real person & bank freeze & Over US\$499,000 transferred on March 26, 2025; the full amount withheld or seized by March 28 (Singapore Police Force) & full\\
A21 & 2025-03-28 & Myanmar earthquake: AI-generated aftermath videos go viral & Fabrication: scene & fact check & One Instagram clip over 1.7 million views (AAP) & full\\
R12 & 2025-03 & Wolf River Electric v. Google (alleges AI Overview falsely reported an Attorney General lawsuit) & Confabulation: direct & none reported & Alleged (complaint): canceled contracts incl. one of US\$150,000; damages sought US\$110M-210M; plaintiffs' letter claims US\$24.7M damages in 2024 & full\\
A23 & 2025-05 & India-Pakistan: Grok misidentifies footage when users ask it to fact-check & Confabulation: direct & none reported & None quantified & full\\
A22 & 2025-05-08 & India-Pakistan: lip-synced deepfake of Pakistan's military spokesman “admitting” jet losses & Impersonation: real person & community note, fact check & Shared nearly 700,000 times on X; quoted by NDTV, Free Press Journal, The Statesman, Firstpost (two later deleted) & full\\
N07 & 2025-05-17 & Buenos Aires: deepfake of former president Mauricio Macri withdraws a candidacy hours before the vote & Impersonation: real person; Fabrication: event & court, official rebuttal & None measured; the electoral tribunal ordered X to remove the posts within two hours & full\\
R08 & 2025-05-18 & Chicago Sun-Times/Philadelphia Inquirer syndicated summer reading list with nonexistent books & Confabulation: mediated & unknown & Only 5 of 15 titles real (NPR/GBH); writer said “more than half” fake & full\\
N16 & 2025-05-25 & Élysée Palace first suggests that authentic footage of the Macrons on their aircraft was AI-made & Denial: party & provenance evidence & Authenticity confirmed by the palace the next day, after the news agency published the footage in full & full\\
W3 & 2025-06 & Israel-Iran war: AI-generated strike-damage videos & Fabrication: scene & fact check & None measured for the AI clips (CBS: fabricated visuals drew “millions of views” collectively, no per-clip figure) & full\\
R03 & 2025-06-06 & R (Ayinde) v Haringey; Al-Haroun v Qatar National Bank [2025] EWHC 1383 (Admin) & Confabulation: mediated & court, professional sanction & Ayinde: 5 fake authorities; court could not determine whether AI was used (deliberate fabrication or AI use with untruthful denial); contempt threshold met but proceedings not initiated. Al-Haroun: 18 of 45 cited authorities did not exist; lay client admitted using AI tools & full\\
A24 & 2025-06-13 & Israel-Iran war: Grok gives contradictory verdicts on AI war videos & Confabulation: direct & community note & About 130,000 conflict-related Grok posts (Jun 12–15); AI airport video 6.8M views; 312 Grok replies, 31\% confirming damage before a Community Note & full\\
N24 & 2025-06-14 & Philippines: synthetic ``students'' oppose the impeachment of Vice President Sara Duterte & Impersonation: persona & fact check, detector & 8.6 million views of reposts by June 18, 2025 (VERA Files) & full\\
A25 & 2025-06-23 & PRISONBREAK: X network assessed by Citizen Lab as likely Israeli-run posts AI video of the Evin prison strike & Fabrication: scene; Impersonation: real person; Scale & none reported & Top post about 46,000 views and 3,500 likes; some media republished the AI video as real; about 53 accounts & full\\
N22 & 2025-06-30 & South Africa: Northbound Processing v. Diamond and Precious Metals Regulator (invented authorities) & Confabulation: mediated & court, professional sanction & Two invented cases cited, two more incorrect citations in the corrected version; legal team referred to the Legal Practice Council & full\\
R18 & 2025-06 & AI voice/text impersonation of Secretary of State Marco Rubio on Signal & Impersonation: real person & unknown & At least 5 targets contacted (3 foreign ministers, a governor, a member of Congress); no reported success & full\\
A26 & 2025-07 & Kenya: AI videos of President Ruto “resigning” during deadly protests & Impersonation: real person; Fabrication: event & fact check & Main clip over 1.4 million TikTok views (Africa Check via Africanews) & part\\
N21 & 2025-07 & Deloitte Australia repays part of its fee for a government report with invented references & Confabulation: mediated & expert analysis & Final installment of a contract worth about A\$440,000 repaid; more than a dozen invented references and an invented court quotation removed (The Register) & full\\
N15 & 2025-09-02 & Donald Trump calls a video of items thrown from a White House window AI-generated & Denial: party & expert analysis & The claim was contradicted by his own press office, which had told news outlets hours earlier that the video showed a contractor & full\\
A27 & 2025-10 & Sudan: AI “atrocity” videos after El Fasher falls to the RSF & Fabrication: scene & fact check & One TikTok clip over 30M views (Misbar); one account posted 21 AI Sudan videos in a week, only one disclosed as AI & full\\
N09 & 2025-10-21 & Ireland: synthetic RTÉ News bulletin shows presidential candidate Catherine Connolly withdrawing & Impersonation: real person; Fabrication: event & platform moderation, platform label & Almost 30,000 Facebook views in about 12 hours (Irish Times); over 160,000 views (The Journal) & full\\
N10 & 2025-10-28 & Hungary: governing-party campaign chief posts an AI video of opposition leader Péter Magyar on pensions & Impersonation: real person & none reported & None measured & full\\
N17 & 2025-11-22 & Brazil: users call an official video of Jair Bolsonaro's damaged ankle monitor AI-generated & Denial: users & provenance evidence, fact check & About 50,000 TikTok views and hundreds of Facebook shares of the false claim (Aos Fatos) & part\\
N20 & 2025-12 & Grok used to undress women and some children in photographs posted on X & Fabrication: event; Scale & regulator enforcement, platform moderation & Number of victims not established; two countries blocked the service temporarily and the UK regulator opened an investigation & full\\
N08 & 2025-12-10 & France: synthetic television report announces a coup & Fabrication: event; Impersonation: persona & none reported & 12 to 13 million Facebook views; an African head of state wrote to President Macron in alarm (Macron) & full\\
N23 & 2025-12-14 & Bondi Beach attack: Grok calls authentic footage old or staged and misidentifies the man who disarmed a gunman & Confabulation: direct & fact check & None quantified & full\\
A32 & 2025-12-15 & Bangladesh 2026 election: AI “voter” testimonials, synthetic endorsers and fake Trump voice on Facebook & Impersonation: persona; Impersonation: real person; Fabrication: event & fact check, detector & Daily Star: 97 AI items from 19 Facebook entities (Dec 14, 2025-Jan 14, 2026), about 1.6M engagements within 24 h; Dismislab: 35 AI videos on one page, most-viewed over 8M views & full\\
N05 & 2026-01 & Schwyz, Switzerland: business owner deceived by telephone with the AI-altered voice of a known partner & Impersonation: real person & none reported & Several million Swiss francs transferred to an account in Asia; discovered only after payment (cantonal police) & full\\
A28 & 2026-01-03 & Venezuela: AI images and videos of Maduro's capture and “celebrations” & Fabrication: scene; Impersonation: real person & detector, fact check & Image 4.6M views; Spanish X post 2.6M; Musk-shared video 5.6M (Euronews); “Wall Street Apes” video 5.3M (PolitiFact) & full\\
N19 & 2026-01-22 & White House posts an arrest photograph altered to show a protester crying & Fabrication: scene & none reported & No reach reported; the authentic photograph had been posted about 30 minutes earlier by the homeland security secretary & full\\
N12 & 2026-02 & Thailand: deepfake of party leader Natthaphong Ruengpanyawut admits vote buying & Impersonation: real person; Fabrication: event & fact check & None measured & part\\
A29 & 2026-03 & 2026 Iran war: AI strike imagery, some shared by accounts AP describes as Iranian government-associated & Fabrication: scene; Scale & detector, fact check & Full Fact: at least 15 miscaptioned videos and 8 AI images in one roundup; SynthID watermarks on Khamenei and Al Udeid fakes & full\\
A30 & 2026-03-12 & Netanyahu's real videos called AI by IRGC-run Tasnim; Grok labels the cafe clip a “deepfake” & Denial: party; Denial: automated; Confabulation: direct & provenance evidence & None measured & full\\
N11 & 2026-04 & Peru: synthetic ``citizen of Puno'' rejects a vice-presidential candidate & Impersonation: persona & fact check, detector & Over 460,000 TikTok views (Ama Llulla) & part\\
N14 & 2026-08 & Nigeria: senator Francis Fadahunsi calls an authentic video of his ``kill'' remark AI-generated & Denial: party & fact check & The claim was rejected: FactCheckHub found the video authentic, and his own office had already explained the remark as a metaphor & full\\
N18 & 2026-09 & Brazil: users call an authentic image of a Supreme Court justice leaving an aircraft AI-generated & Denial: users & fact check & None measured & part\\
N13 & 2026-09-01 & Brazil: deepfake of a television news anchor announces a request to detain a Supreme Court justice & Impersonation: real person; Fabrication: event & fact check & 420,300 TikTok views by September 2, 2026, before removal (Comprova) & full\\
A31 & 2026-10 & South Africa local elections: deepfake of Nelson Mandela tells voters to abandon the ANC & Impersonation: real person & none reported & None measured; viral clip of a 94-year-old voter who believed it & part\\
\end{longtable}

}
\end{document}